\pdfoutput=1
\documentclass{article}

\usepackage{arxiv}

\usepackage[utf8]{inputenc}
\usepackage[T1]{fontenc}
\usepackage{amsmath,amssymb,amsthm,bm,booktabs,xcolor,cite}
\usepackage{graphicx}
\usepackage{url}
\usepackage{microtype}
\usepackage{tikz}
\usetikzlibrary{arrows.meta,positioning}
\usepackage{pgfplots}
\pgfplotsset{compat=1.16}
\usepackage[hidelinks]{hyperref}

\usepackage{authblk}

\newcommand{\R}{\mathbb{R}}
\newcommand{\E}{\mathbb{E}}
\newcommand{\N}{\mathcal{N}}
\newcommand{\CN}{\mathcal{CN}}
\newcommand{\tr}{\operatorname{tr}}
\newcommand{\diag}{\operatorname{diag}}
\newcommand{\vect}[1]{\bm{#1}}

\newtheorem{lemma}{Lemma}
\newtheorem{proposition}{Proposition}
\newtheorem{corollary}{Corollary}
\newtheorem{remark}{Remark}

\title{Noise-OFDM: Estimation and Detection for Noise-Based Communication over Frequency-Selective Channels}

\renewcommand{\shorttitle}{Noise-OFDM over Frequency-Selective Channels}

\author[1]{Hadi Zayyani\thanks{\texttt{hadi.zayyan@posdoc.inatel.br}}}
\author[1]{Nargess Sadeghzadeh-Nokhodberiz\thanks{\texttt{nargess@posdoc.inatel.br}}}
\author[1]{Felipe A. P. de Figueiredo\thanks{\texttt{felipe.figueiredo@inatel.br}}}
\author[1]{Rausley A. A. de Souza\thanks{\texttt{rausley@inatel.br}}}
\author[2]{Fatma S. Alrayes\thanks{\texttt{Fsalrayes@pnu.edu.sa}}}
\author[3]{Muhammad Attique Khan\thanks{\texttt{attique.khan@ieee.org}}}
\affil[1]{National Institute of Telecommunications (Inatel), Santa Rita do Sapuca\'{\i}, MG, Brazil}
\affil[2]{Information Systems Department, College of Computer and Information Sciences, Princess Nourah bint Abdulrahman University, 11671, Riyadh, Saudi Arabia}
\affil[3]{Center for AI, Prince Mohammad bin Fahd University, Alkhobar, Saudi Arabia}

\date{December 28, 2026}

\begin{document}
\maketitle

\begin{abstract}
Noise-based communication conveys bits through the variance of noise waveforms and suits low-power IoT links. Over a frequency-selective channel, the received power becomes a mixture of the powers of several transmitted symbols, which complicates channel estimation and detection. This paper proposes noise-OFDM: a cyclic prefix and a DFT turn the memory channel into parallel flat subcarriers whose outputs are independent Gaussian variables with bit-dependent variance. We derive the exact separable likelihood, prove that the channel power response (the autocorrelation of the taps) is identifiable from any training sequence, give its Fisher information, and develop moment, contrast, and exact structured ML estimators that are asymptotically efficient. The optimal noncoherent detector is a spectrally weighted energy detector. We derive its exact bit error probability (BEP), Chernoff bounds, and high- and low-SNR behavior, including the gain over equal-weight energy detection, and show that the BEP penalty of channel estimation is of second order in the number of training symbols. As a benchmark, we develop the exact-likelihood time-domain receiver (identifiability, ML, EM, and sequence detectors) for an arbitrary symbol-to-memory ratio. Simulations of the channel estimators at equal training budget show that the structured noise-OFDM ML estimator follows its Cram\'er--Rao bound and is comparable to exact time-domain ML, that per-subcarrier estimators are about an order of magnitude less accurate, and that exact ML and EM are far more accurate than the quasi-ML estimator for the tap powers. In a detector comparison at equal rate, noise-OFDM is close to the exact time-domain sequence detectors at low SNR and far better than the time-domain energy detector, whose error floor exceeds $2\times10^{-2}$. For short blocks ($T<L$), the exact time-domain detectors reach a given BER with fewer samples per bit than noise-OFDM, whose CP imposes a minimum block length, but they are much more complex.
\end{abstract}


\section{Introduction}
Noise-based communication has attracted attention for ultra-low-power Internet-of-Things (IoT) links and for covert communication in sixth-generation (6G) networks~\cite{wang2023,chen2023}. Instead of a deterministic carrier, information is conveyed by the statistical properties of noise-like waveforms, most commonly their variance. The idea was introduced by Kish, who studied zero-signal-power communication and secure key exchange with thermal noise and Kirchhoff's law~\cite{kish2005}, it was further developed in~\cite{kish2006,kapetanovic2022}, and it was framed for wireless communications by Basar as thermal noise modulation (TherMod)~\cite{basar2023} and, more generally, as noise modulation (NoiseMod), which also covers externally generated noise signals~\cite{basar2024}.

Since then, a family of schemes has been proposed. The optimal detection and the performance of thermal noise modulation were analyzed in~\cite{alshawaqfeh2024}, and on-off digital noise modulation, which clips the signal for one of the bits, was proposed in~\cite{anjos2025}. Binary variance keying has also been extended to a four-resistor scheme based on the Kirchhoff-law-Johnson-noise (KLJN) principle with enhanced reliability~\cite{salem2025}, to Flip-KLJN with random resistance flipping for secure key exchange~\cite{tasci2025}, to ternary noise modulation~\cite{bilgin2026}, to spread-spectrum noise modulation~\cite{zayyani2026ssnm}, to noise modulation combined with wireless energy transfer~\cite{yapici2025}, to noise-domain non-orthogonal multiple access~\cite{yapici2025nd}, and to hybrid noise and jamming modulation for anti-jamming~\cite{shi2025}. Higher-order noise modulations are presented as Quadratic noise modulation in \cite{ZayyWCL26}, 8-ary noise modulation in \cite{Zayy26_OJCOMS}, composite 16-ary noise modulation in \cite{Zayy26_16ary_CL}, and an M-ary thermal noise modulation in \cite{Alsh26_IoT}. A survey of these developments is given in~\cite{dasilva2025}.

Noise-based communication is particularly attractive for emerging Internet of Things (IoT) applications, including battery-powered
wireless sensor networks, industrial monitoring, and low-power wide-area networks, where energy efficiency, low-complexity transceivers, and reliable data delivery are essential requirements.
Recent studies have investigated noise-based communication in advanced wireless environments. In particular, IRS-assisted SIMO
noise communication has been considered through an optimization-based phase-design framework, demonstrating the potential of noise-based
signaling in reconfigurable wireless environments
\cite{sadeghzadeh2026}. In parallel, IoT-oriented communication technologies such as LoRa have motivated extensive research on channel acquisition and reliable preamble detection
\cite{kang2024,kang2022}. Channel estimation has also been investigated in RIS-assisted IoT wireless systems, where reducing
training overhead and computational complexity is particularly
important \cite{amri2023}. Furthermore, frequency-selective
propagation and colored noise have been explicitly considered in
OFDM-based integrated sensing and communication for the
Internet of Everything \cite{wen2025}.

Despite these advances, the problem of noise-based communication
over channels with memory remains an important challenge.
In practical IoT deployments, multipath propagation introduces
frequency selectivity, such that the received signal depends on
multiple previous transmitted samples. Consequently, the received
noise statistics are temporally correlated, and the channel memory
must be explicitly considered in the design of optimal detection
and channel-estimation algorithms. This issue is particularly
important for low-power IoT devices, where conventional coherent
receivers and computationally demanding sequence detection
algorithms may be undesirable. These considerations motivate the
development of efficient noncoherent communication techniques
that exploit the statistical structure of noise-modulated signals
while explicitly accounting for frequency-selective channel
memory. In this context, the present work investigates
noise-based communication over finite-impulse-response (FIR)
frequency-selective channels and develops an OFDM-based framework
for channel estimation and optimal noncoherent detection.

In channel estimation in noise modulation, most of these analyses assume flat fading and rely either on noncoherent energy detection or on channel knowledge~\cite{dasilva2025}. Noncoherent detection avoids channel estimation, but it can suffer a severe error floor in fading, which makes the estimation of the channel state desirable~\cite{figueiredo2026}. Channel estimation is not straightforward in noise-based links because there are no deterministic pilots: the information resides in the power of the waveform and the receiver does not know the transmitted noise realization, so classical pilot-based techniques do not apply. The first framework for channel estimation in noise-based communication uses known bits as pilots to estimate the squared channel envelope, derives the Cram\'er--Rao bound (CRB) and a barrier-modified ML estimator, and recommends all-one pilots~\cite{shen2025}. The optimal detection of thermal noise communication under Rician fading, including channel estimation within a coherence interval, was analyzed in~\cite{eljbari2025}, and the survey~\cite{dasilva2025} lists channel estimation among the open challenges.

In the channels with memory, frequency-selective propagation is typical of environments in which low-power IoT links operate, such as power lines, underwater acoustic channels, and indoor multipath~\cite{zimmermann2002,kilfoyle2000,saleh1987}. In a channel with memory, the received power at each sample is a linear mixture of the transmit powers of the last $L$ samples. Our recent letter~\cite{zayyani2026qml} addressed this case, to our knowledge for the first time: it estimated the tap powers of a quasi-static $L$-tap channel with a Gaussian quasi-maximum likelihood (QML) estimator and used a threshold detector that depends on the channel only through the sum of the tap powers. That solution is designed for the slow-fading regime $T\gg L$, where $T$ is the number of noise samples per bit duration, in which inter-symbol interference (ISI) affects only a negligible fraction of each bit interval. When $T$ is comparable to or smaller than $L$, ISI is no longer negligible and the time-domain receiver becomes complicated.

In this paper, we apply orthogonal frequency-division multiplexing to noise modulation. With a cyclic prefix (CP) at least $L-1$ samples long, the channel becomes a set of parallel flat subcarriers, each carrying noise whose variance encodes the bit. The subcarrier outputs are independent complex Gaussian variables, so the likelihood is exact and separable, ISI disappears for any $T/L$, and the receiver needs only the power response of the channel. So, the contributions of this paper are:

\begin{enumerate}
\item \emph{Noise-OFDM signaling and exact model:} the noise-OFDM scheme with its exact separable Gaussian model, the identifiability of the channel power response (the autocorrelation $\vect{\rho}$ of the taps) from any training sequence whenever $N_{\rm c}\ge2(L-1)$.
\item \emph{Estimators, detector, and analysis:} moment, contrast, per-subcarrier ML, and structured ML estimators with their variances and the CRB; the optimal noncoherent weighted detector with its exact BEP, Chernoff bounds, high- and low-SNR behavior, and a second-order BEP penalty for channel estimation is proposed.
\item \emph{Time-domain benchmark and simulations:} the exact-likelihood time-domain receiver for single-carrier noise modulation (identifiability, ML, EM, and sequence detectors) and simulations comparing the estimators and the detectors at equal rate, including short blocks ($T<L$).
\end{enumerate}

The remainder of the paper is organized as follows. Section~\ref{sec:model} introduces the system model, Section~\ref{sec:ofdm} develops the noise-OFDM solution, Section~\ref{sec:td} describes the time-domain benchmark, Section~\ref{sec:comp} compares the complexity, Section~\ref{sec:sim} presents the simulations, and Section~\ref{sec:concl} concludes.

\textbf{Notation.} Boldface denotes vectors and matrices; $(\cdot)^T$ is the transpose; $\N(\vect{0},\vect{C})$ and $\CN(0,c)$ are real Gaussian and circular complex Gaussian laws; $\diag(\cdot)$ builds a diagonal matrix; $\tr(\cdot)$ is the trace; $\lceil\cdot\rceil$ is the ceiling.

\section{System Model}
\label{sec:model}

\subsection{Noise-Modulated Transmission}
\label{sec:sctx}
Alice sends $K$ bits $b_k\in\{0,1\}$, $k=0,\dots,K-1$, to Bob. Bit $b_k$ occupies the interval of $T$ samples $kT\le n\le (k+1)T-1$. The transmitted samples are zero-mean white Gaussian,
\begin{align}
s(n)&\sim\N\big(0,\sigma_s^2(n)\big),\label{eq:tx}\\
\sigma_s^2(n)&=\sigma_{b_{\lfloor n/T\rfloor}}^2,
\end{align}
with $\sigma_{0}^2=\sigma_L^2<\sigma_1^2=\sigma_H^2$, and $\sigma_s^2(n)=0$ for $n<0$. The samples $\{s(n)\}$ are mutually independent. Information is carried by the variance pattern; the realizations of $s(n)$ are not known at Bob.

\subsection{Memory (Frequency-Selective) Channel}
The channel is a quasi-static $L$-tap finite impulse response (FIR) filter
\begin{equation}
\vect{h}=[h_0,h_1,\dots,h_{L-1}]^T\in\R^L,
\end{equation}
constant over the training and data frames and treated as a \emph{deterministic unknown}. Large-scale path loss is absorbed in $\vect{h}$. The received signal is
\begin{align}
y(n)&=\sum_{i=0}^{L-1}h_i\,s(n-i)+w(n),\label{eq:rx}\\
w(n)&\sim\N(0,\sigma_w^2).
\end{align}
with $w(n)$ white and independent of $s(n)$. The noise variance $\sigma_w^2$ and the two constellation variances $\sigma_L^2,\sigma_H^2$ are known at Bob. ``Memory'' refers to the input--output memory of the FIR channel; no recursive structure is assumed.

\subsection{Frame Structure: Training and Data}
\label{sec:frame}
\begin{itemize}
\item \textbf{Training.} A known bit sequence $\vect{b}^{\rm tr}\in\{0,1\}^{M}$ is sent $N_r$ times. Each repetition is preceded by silence (zero padding), so that the $q$-th repetition produces an observation $\vect{y}^{(q)}\in\R^{N}$, $N=MT$, and the repetitions are independent and identically distributed given $\vect{h}$.
\item \textbf{Data.} After training, $K_d$ unknown bits are sent. Bob observes $\vect{y}^{\rm d}\in\R^{N_d}$, $N_d=K_dT$. The channel memory causes the last $m$ training bits to influence the first samples of the data frame; these bits are known and enter the variance pattern.
\end{itemize}

\subsection{Noise-OFDM Transmission}
\label{sec:ofdmtx}
The proposed solution is noise-OFDM, which removes ISI without a trellis. It uses $N_{\rm c}$ subcarriers and a CP of length $N_{\rm cp}\ge L-1$, and one OFDM symbol carries one bit. The transmit frequency-domain symbols satisfy $X_k\sim\CN(0,\sigma_b^2)$ for $1\le k\le N_{\rm c}/2-1$ and $X_0,X_{N_{\rm c}/2}\sim\N(0,\sigma_b^2)$, with the Hermitian symmetry $X_{N_{\rm c}-k}=X_k^{*}$ so that the time-domain signal
\begin{equation}
x(n)=\frac{1}{\sqrt{N_{\rm c}}}\sum_{k=0}^{N_{\rm c}-1}X_k\,e^{\,j2\pi kn/N_{\rm c}}
\end{equation}
is real, white, and has variance $\sigma_b^2$. After CP removal and an $N_{\rm c}$-point DFT,
\begin{align}
Y_k&=H_k X_k+W_k,\\
H_k&=\sum_{i=0}^{L-1}h_i\,e^{-j2\pi ki/N_{\rm c}},
\end{align}
with $W_k\sim\CN(0,\sigma_w^2)$ (real for $k\in\{0,N_{\rm c}/2\}$). The subcarrier outputs are independent given $b$, with
\begin{align}
Y_k&\sim\CN\big(0,\,C_{b,k}\big),\\
C_{b,k}&=|H_k|^2\sigma_b^2+\sigma_w^2,
\end{align}
\begin{equation}
|H_k|^2=\rho_0+2\sum_{d=1}^{L-1}\rho_d \cos\frac{2\pi kd}{N_{\rm c}},
\label{eq:Hk}
\end{equation}
where $\rho_d=\sum_{i=0}^{L-1-d}h_ih_{i+d}$ is the autocorrelation of $\vect{h}$. By Parseval, $\frac{1}{N_{\rm c}}\sum_k|H_k|^2=\rho_0=\sum_i r_i$ with the tap powers $r_i=h_i^2$, which is the quantity on which the slow-regime detector of~\cite{zayyani2026qml} depends. The price of ISI removal is the CP overhead
\begin{equation}
\eta=\frac{N_{\rm cp}}{N_{\rm c}+N_{\rm cp}}.
\end{equation}

\subsection{Modulator and Demodulator Architecture}
\label{sec:arch}
\begin{figure}[!t]
\centering
\begin{tikzpicture}[
  font=\scriptsize,
  >=Stealth,
  blk/.style={draw,rectangle,rounded corners=1pt,minimum width=1.9cm,minimum height=0.95cm,align=center,inner sep=2pt},
  chn/.style={blk,fill=gray!15},
  trn/.style={blk,dashed},
  tag/.style={font=\tiny\bfseries,inner sep=1pt,anchor=south west},
  node distance=0.32cm
]
\node[blk] (T1) {Variance mapper\\[-1pt]$b\mapsto\sigma_b^2$};
\node[blk,right=of T1] (T2) {Noise generator\\[-1pt]$X_k\sim\CN(0,\sigma_b^2)$};
\node[blk,right=of T2] (T3) {Hermitian mapper\\[-1pt]$X_{N_{\rm c}-k}=X_k^{*}$};
\node[blk,right=of T3] (T4) {IFFT\\[-1pt]$N_{\rm c}$ points};
\node[blk,right=of T4] (T5) {CP insertion, P/S\\[-1pt]$N_{\rm cp}\ge L-1$};
\node[chn,right=of T5] (C1) {Memory channel\\[-1pt]$\bm h$ ($L$ taps)};
\node[chn,right=of C1] (C2) {Receiver noise\\[-1pt]$w(n)$};
\draw[<-] (T1.west) -- ++(-0.65,0) node[midway,above] {$b$};
\foreach \a/\b in {T1/T2,T2/T3,T3/T4,T4/T5,T5/C1,C1/C2} \draw[->] (\a.east) -- (\b.west);
\foreach \n in {T1,T2,T3,T4,T5} \node[tag] at (\n.north west) {\n};
\node[tag] at (C1.north west) {C1};
\node[tag] at (C2.north west) {C2};
\node[blk,below=1.25cm of C2] (R1) {CP removal, S/P\\[-1pt]drop $N_{\rm cp}$ samples};
\node[blk,left=of R1] (R2) {FFT\\[-1pt]keep $k\le N_{\rm c}/2$};
\node[blk,left=of R2] (R3) {Square-law\\[-1pt]$Z_k=|Y_k|^2$};
\node[blk,left=of R3] (R6) {Weighted combiner\\[-1pt]$\sum_kc_k\hat w_kZ_k$};
\node[blk,left=of R6] (R7) {Comparator\\[-1pt]$\hat\Lambda\gtrless0$};
\draw[->] (C2.south) -- (R1.north) node[midway,right] {$y(n)$};
\foreach \a/\b in {R1/R2,R2/R3,R3/R6,R6/R7} \draw[->] (\a.west) -- (\b.east);
\draw[->] (R7.west) -- ++(-0.65,0) node[midway,above] {$\hat b$};
\foreach \n/\t in {R1/R1,R2/R2,R3/R3,R6/R6,R7/R7} \node[tag] at (\n.north west) {\t};
\node[trn,below=1.15cm of R3] (R4) {Power-response\\[-1pt]estimator $\hat{\bm G}$};
\node[trn,left=of R4] (R5) {Weights, threshold\\[-1pt]$\hat w_k,\ \theta$};
\node[tag] at (R4.north west) {R4};
\node[tag] at (R5.north west) {R5};
\draw[->,dashed] (R3.south) -- (R4.north) node[midway,right] {$Z_{k,j}$};
\draw[->] (R4.west) -- (R5.east);
\draw[<-] (R4.east) -- ++(0.75,0) node[right] {$\sigma_j^2,\sigma_w^2$};
\draw[->] (R5.north) -- (R6.south) node[midway,right] {$\hat w_k$};
\draw[->] (R5.west) -| (R7.south) node[pos=0.25,above] {$\theta$};
\end{tikzpicture}
\caption{Block diagram of the noise-OFDM modulator (top row), the channel, and the demodulator (middle row, signal flowing right to left). Dashed blocks form the training-mode branch that estimates the power response $\hat{\bm G}$ and sets the weights and the threshold of the detector.}
\label{fig:blockdiagram}
\end{figure}
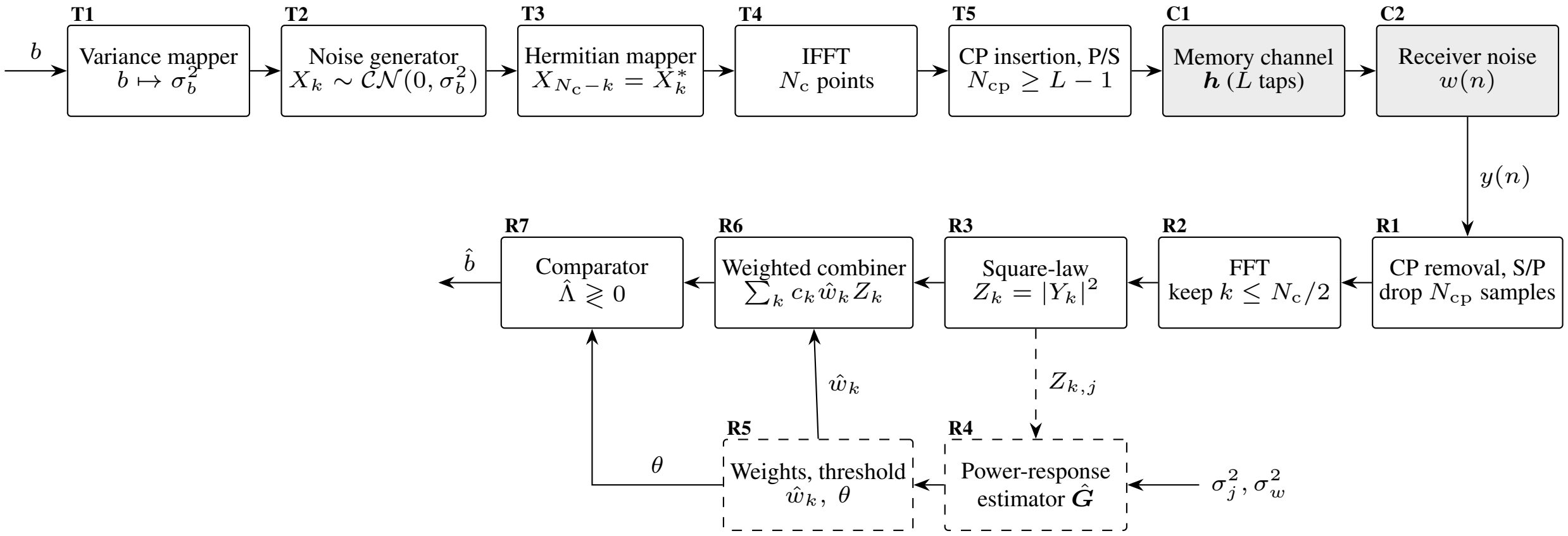

Fig.~\ref{fig:blockdiagram} shows the noise-OFDM link. The modulator has five subsystems (T1--T5), the channel two (C1, C2), and the demodulator seven (R1--R7), which are listed in Table~\ref{tab:subsystems}. In data mode the receiver chain is R1--R2--R3--R6--R7. The dashed branch (R4, R5) is active during training: it estimates the channel power response from the known bits and updates the weights and the threshold once per frame. No channel phase and no carrier or symbol synchronization beyond the OFDM frame timing is used by the detection chain.
\textbf{Signal flow for modulator:}
\begin{enumerate}
\item[T1] \emph{Variance mapper:} The bit $b$ of each OFDM symbol selects only a power level, $\sigma_b^2\in\{\sigma_L^2,\sigma_H^2\}$. No amplitude or phase carries information, so the receiver needs no phase reference.
\item[T2] \emph{Noise generator:} It draws independent zero-mean Gaussian variables with variance $\sigma_b^2$: complex for $1\le k\le N_{\rm c}/2-1$ and real for $k=0$ and $k=N_{\rm c}/2$, which gives $N_{\rm c}$ real degrees of freedom per symbol. This block is the only source of randomness and is the ``noise modulation'' itself.
\item[T3] \emph{Hermitian mapper:} Copying the conjugates of the first half of the spectrum into the second half makes the IFFT output real, so a single real baseband branch suffices (no I/Q pair).
\item[T4] \emph{IFFT:} The unitary transform maps the subcarrier variables to the time-domain sequence $x(n)$, which is white and Gaussian with variance $\sigma_b^2$, i.e., it has the same power as the subcarriers.
\item[T5] \emph{CP insertion and P/S:} The last $N_{\rm cp}\ge L-1$ samples of $x(n)$ are repeated in front of the block. The prefix carries no new information; it makes the linear convolution with the channel act as a circular convolution on the $N_{\rm c}$ samples that are kept at the receiver. Consecutive OFDM symbols are independent, since each uses fresh noise.
\end{enumerate}
\textbf{Channel:} C1 filters the block with the $L$ unknown taps and C2 adds white receiver noise, giving $y(n)=\sum_ih_is(n-i)+w(n)$.
\textbf{Signal flow for demodulator:}
\begin{enumerate}
\item[R1] \emph{CP removal:} The first $N_{\rm cp}$ samples of each block contain the tail of the previous symbol (ISI) and are discarded; the remaining $N_{\rm c}$ samples are the circular convolution of $x(n)$ with $\vect{h}$ plus noise.
\item[R2] \emph{FFT:} The FFT diagonalizes the circular convolution, $Y_k=H_kX_k+W_k$, so the frequency-selective channel becomes $N_{\rm c}$ parallel flat channels. Only the $K=N_{\rm c}/2+1$ outputs of the first half spectrum are kept, since the others are conjugates.
\item[R3] \emph{Square-law detector:} Because the phase of $X_k$ is uniformly random, the phase of $Y_k$ carries no information. The statistic $Z_k=|Y_k|^2$ is exponentially distributed with mean $C_{b,k}=\sigma_b^2|H_k|^2+\sigma_w^2$ (a scaled $\chi_1^2$ variable for the two real subcarriers), so the bit is encoded in its mean.
\item[R6] \emph{Weighted combiner:} The $Z_k$ are combined with weights $c_k\hat w_k$, which are larger on subcarriers where the channel is strong and the two hypotheses are easier to tell apart. The combined value is the log-likelihood ratio $\hat\Lambda+\theta$.
\item[R7] \emph{Comparator:} It compares the combined value with the threshold $\theta$ and outputs $\hat b$. The pair (R6, R7) is the optimal noncoherent detector of Section~\ref{sec:ofdmdet}.
\end{enumerate}
\textbf{Training mode:} During the training symbols the bits and hence the variances $\sigma_j^2$ are known. R3 passes $Z_{k,j}$ to the power-response estimator R4, which returns $\hat{\vect{G}}$ (Section~\ref{sec:ofdmest}); R5 turns it into the weights $\hat w_k$ and the threshold $\theta$, and these stay fixed until the next training frame. R4 and R5 are not used on the data path, so detection runs at the cost of one FFT and $O(N_{\rm c})$ operations per bit.
\\
\textbf{Design choices:} The CP length must satisfy $N_{\rm cp}\ge L-1$ to remove ISI, the number of subcarriers must satisfy $N_{\rm c}\ge2(L-1)$ for the power response to be identifiable (Section~\ref{sec:ofdmident}), and the CP overhead $\eta=N_{\rm cp}/(N_{\rm c}+N_{\rm cp})$ decreases as $N_{\rm c}$ grows. A larger $N_{\rm c}$ also increases the number of independent observations per bit and lowers the BEP (Section~\ref{sec:ofdmbep}).

\begin{table}[!t]
\centering
\caption{Subsystems of the noise-OFDM modulator, channel, and demodulator}
\label{tab:subsystems}
\small
\setlength{\tabcolsep}{4pt}
\begin{tabular}{@{}p{0.3in}p{1.4in}p{3.0in}p{1.4in}@{}}
\toprule
ID & Subsystem & Operation & Parameters \\
\midrule
T1 & Variance mapper & $b\mapsto\sigma_b^2$, with $\sigma_0^2=\sigma_L^2$ and $\sigma_1^2=\sigma_H^2$; one bit per OFDM symbol (known bits in training) & $1/(N_{\rm c}+N_{\rm cp})$ bit/sample \\
T2 & Noise generator & independent $X_k\sim\CN(0,\sigma_b^2)$ for $1\le k\le N_{\rm c}/2-1$; $X_0,X_{N_{\rm c}/2}\sim\N(0,\sigma_b^2)$ & $N_{\rm c}$ real Gaussian variables \\
T3 & Hermitian mapper & $X_{N_{\rm c}-k}=X_k^{*}$ for $1\le k\le N_{\rm c}/2-1$ & makes $x(n)$ real \\
T4 & IFFT & $x(n)=\frac1{\sqrt{N_{\rm c}}}\sum_kX_ke^{j2\pi kn/N_{\rm c}}$ & $N_{\rm c}$ points; $x(n)$ white, variance $\sigma_b^2$ \\
T5 & CP insertion, P/S & prepend the last $N_{\rm cp}$ samples of $x(n)$, then serialize to $s(n)$ & $N_{\rm cp}\ge L-1$; overhead $\eta$ \\
\midrule
C1 & Memory channel & $\sum_{i=0}^{L-1}h_i\,s(n-i)$ & $L$ unknown taps, quasi-static \\
C2 & Receiver noise & $y(n)=\cdot+w(n)$ & $\sigma_w^2$ known (or estimated) \\
\midrule
R1 & CP removal, S/P & discard the first $N_{\rm cp}$ samples and buffer $N_{\rm c}$ samples & removes ISI \\
R2 & FFT & $Y_k=\frac1{\sqrt{N_{\rm c}}}\sum_ny(n)e^{-j2\pi kn/N_{\rm c}}=H_kX_k+W_k$; keep $k=0,\dots,N_{\rm c}/2$ & $K=N_{\rm c}/2+1$ outputs \\
R3 & Square-law detector & $Z_k=|Y_k|^2$ & noncoherent, phase discarded \\
R4 & Power-response estimator & (training) $\hat{\bm G}=\bm D\hat{\bm\rho}$ from $\{Z_{k,j}\}$ by the moment or NOFDM-ML estimators & $S$ symbols, known $\sigma_j^2$ \\
R5 & Weights, threshold & $\hat C_{b,k}=\sigma_b^2\hat G_k+\sigma_w^2$, $\hat r_k=\hat C_{1,k}/\hat C_{0,k}$, $\hat w_k=1/\hat C_{0,k}-1/\hat C_{1,k}$, $\theta=\sum_kc_k\ln\hat r_k$ & once per frame \\
R6 & Weighted combiner & $\sum_kc_k\hat w_kZ_k$ & $O(N_{\rm c})$ \\
R7 & Comparator & $\hat b=\mathbf{1}\{\sum_kc_k\hat w_kZ_k>\theta\}$ & equal priors \\
\bottomrule
\end{tabular}
\end{table}

\section{The Noise-OFDM Solution}
\label{sec:ofdm}
This section develops the proposed solution. A CP of length $N_{\rm cp}\ge L-1$ turns the linear convolution with $\vect{h}$ into a circular one, so after the DFT every subcarrier is flat and the subcarrier outputs are independent given the bit (Section~\ref{sec:ofdmtx} and Fig.~\ref{fig:blockdiagram}). The likelihood is therefore exact and separable, the channel enters only through the power response $G_k=|H_k|^2$ (no phase is needed), and the receiver is noncoherent.

\subsection{Problem Formulation and Likelihood}
\label{sec:ofdmform}
\begin{quote}
\textbf{(P-O1) Estimation:} Given the training observations of $S$ OFDM symbols with known bits, estimate the power response $\vect{G}=\vect{D}\vect{\rho}$ (equivalently the autocorrelation $\vect{\rho}$ of $\vect{h}$). $\vect{G}$ and $\vect{D}$ will be defined in the sequel.
\end{quote}
\begin{quote}
\textbf{(P-O2) Detection:} Given the DFT outputs of a data symbol and the estimate $\hat{\vect{G}}$, decide the transmitted bit $b$ with minimum bit error probability (BEP).
\end{quote}
Consider the noise-OFDM model of Section~\ref{sec:ofdmtx} with $N_{\rm cp}\ge L-1$, so that OFDM symbols do not interfere and the training observations are independent across symbols. Let $S=N_rM$ be the number of training symbols, with known variances $\sigma_j^2\in\{\sigma_L^2,\sigma_H^2\}$, $j=1,\dots,S$, and let $K\triangleq N_{\rm c}/2+1$. For $k=0,\dots,N_{\rm c}/2$ define
\begin{align}
G_k&=|H_k|^2,\qquad Z_{k,j}=|Y_k^{(j)}|^2,\\
C_{j,k}&=\sigma_j^2G_k+\sigma_w^2,
\end{align}
and the weights $c_k=1$ for $1\le k\le N_{\rm c}/2-1$ and $c_k=\tfrac12$ for the real subcarriers $k\in\{0,N_{\rm c}/2\}$. With $\vect{G}=[G_0,\dots,G_{N_{\rm c}/2}]^T$, the exact log-likelihood is, up to a constant,
\begin{equation}
\ell(\vect{G})=-\sum_{k=0}^{N_{\rm c}/2}c_k\sum_{j=1}^{S}\Big[\ln C_{j,k}+\frac{Z_{k,j}}{C_{j,k}}\Big].
\label{eq:llofdm}
\end{equation}
By \eqref{eq:Hk}, the power response is linear in the autocorrelation, $\vect{G}=\vect{D}\vect{\rho}$, where $\vect{D}\in\R^{K\times L}$ has entries
\begin{equation}
D_{k,0}=1,\qquad D_{k,d}=2\cos\frac{2\pi kd}{N_{\rm c}},\ d\ge1.
\end{equation}
The score and the Fisher information of subcarrier $k$ with respect to $G_k$ are
\begin{align}
s_k&=c_k\sum_{j=1}^{S}\frac{\sigma_j^2\,(Z_{k,j}-C_{j,k})}{C_{j,k}^2},\\
\omega_k&=c_k\sum_{j=1}^{S}\frac{\sigma_j^4}{C_{j,k}^2},
\end{align}
since a complex (real) observation $Y\sim\CN(0,C)$ ($\N(0,C)$) has Fisher information $\sigma^4/C^2$ ($\sigma^4/(2C^2)$) for $G$.

\subsection{Identifiability and Fisher Information}
\label{sec:ofdmident}
\begin{proposition}[Identifiability and Fisher information]
\label{prop:ofdmident}
Assume $\sigma_w^2$ is known and $N_{\rm c}\ge2(L-1)$. Then $\vect{\rho}$ (hence $\vect{G}$) is identifiable from the training observations for \emph{any} training sequence, including constant variance, and
\begin{equation}
\vect{I}(\vect{\rho})=\vect{D}^T\vect{\Omega}\vect{D},\quad
\vect{\Omega}=\mathrm{diag}(\omega_0,\dots,\omega_{N_{\rm c}/2}),
\end{equation}
is positive definite. The vector $\vect{h}$ itself is not identifiable from noise-OFDM (only $|H(\omega)|^2$).
\end{proposition}
\begin{proof}
$\E\{Z_{k,j}\}=\sigma_j^2G_k+\sigma_w^2$ with $\sigma_w^2$ known identifies $G_k$ from a single symbol. The columns of $\vect{D}$ are cosine sequences of distinct frequencies sampled on $K\ge L$ grid points (a DCT-I basis), so $\vect{D}$ has full column rank and $\vect{\rho}=\vect{D}^{\dagger}\vect{G}$. The Fisher information follows from the chain rule and $\omega_k>0$. Since $\vect{\rho}$ is the autocorrelation of $\vect{h}$, $\vect{h}$ is determined only up to its spectral factors (Remark~\ref{rem:ambig}).
\end{proof}

\subsection{Channel Estimators}
\label{sec:ofdmest}
We develop moment, per-subcarrier ML, and structured ML estimators from the training likelihood \eqref{eq:llofdm}.

\subsubsection{Moment estimators}
With $\sigma_w^2$ known, the ordinary least-squares fit of $Z_{k,j}-\sigma_w^2$ on $\sigma_j^2$ gives
\begin{equation}
\hat G_k^{\rm OLS}=\max\Big\{0,\ \frac{\sum_j\sigma_j^2(Z_{k,j}-\sigma_w^2)}{\sum_j\sigma_j^4}\Big\}.
\end{equation}
If both variance levels occur ($n_0$ symbols at $\sigma_L^2$ and $n_1$ at $\sigma_H^2$, $\Delta=\sigma_H^2-\sigma_L^2$), the contrast estimator
\begin{equation}
\hat G_k^{\rm CT}=\frac{\bar Z_{k,1}-\bar Z_{k,0}}{\Delta}
\end{equation}
($\bar Z_{k,b}$ the sample mean of $Z_{k,j}$ over the symbols with bit $b$) does not need $\sigma_w^2$. The noise variance then follows from the same moments,
\begin{equation}
\hat\sigma_w^2=\frac1{K}\sum_{k=0}^{N_{\rm c}/2}\frac{\sigma_H^2\bar Z_{k,0}-\sigma_L^2\bar Z_{k,1}}{\Delta}.
\end{equation}

\subsubsection{Per-subcarrier ML}
For each $k$, maximize \eqref{eq:llofdm} over $G_k\ge0$ by Fisher scoring,
\begin{equation}
G_k\leftarrow\Big[G_k+\frac{s_k(G_k)}{\omega_k(G_k)}\Big]_+,
\end{equation}
initialized with $\hat G_k^{\rm OLS}$ plus a small positive constant (to avoid the boundary). The result is denoted $\hat G_k^{\rm ML}$.

\subsubsection{Structured estimators of \texorpdfstring{$\vect{\rho}$}{rho}}
The $K$ per-subcarrier gains depend on only $L$ parameters. The weighted least-squares projection of a per-subcarrier estimate $\hat{\vect{G}}$ onto the structure is
\begin{equation}
\hat{\vect{\rho}}^{\rm LS}=(\vect{D}^T\hat{\vect{\Omega}}\vect{D})^{-1}\vect{D}^T\hat{\vect{\Omega}}\hat{\vect{G}},
\end{equation}
with $\hat{\vect{\Omega}}$ the plug-in of $\vect{\Omega}$ (use $\hat{\vect{\Omega}}=\vect{I}$ for the unweighted fit). The exact ML estimator maximizes $\ell(\vect{D}\vect{\rho})$ subject to $\vect{D}\vect{\rho}>\vect{0}$ (a valid power spectrum). Its gradient is $\vect{D}^T\vect{s}$ with $\vect{s}=[s_0,\dots,s_{N_{\rm c}/2}]^T$ evaluated at $\vect{G}=\vect{D}\vect{\rho}$, which gives the scoring iteration
\begin{equation}
\vect{\rho}\leftarrow\vect{\rho}+(\vect{D}^T\vect{\Omega}\vect{D})^{-1}\vect{D}^T\vect{s},
\label{eq:scoreRho}
\end{equation}
with $\vect{\Omega}$ and $\vect{s}$ at the current $\vect{\rho}$.

\begin{enumerate}
\item[] \textbf{Algorithm NOFDM-ML:}
\item[1.] Compute the DFT of every training symbol to form $Z_{k,j}$.
\item[2.] Compute $\hat G_k^{\rm OLS}$ and set $\vect{\rho}^0=\hat{\vect{\rho}}^{\rm LS}$.
\item[3.] Iterate \eqref{eq:scoreRho} with step halving so that $\vect{D}\vect{\rho}>\vect{0}$ is preserved.
\item[4.] Stop when $\|\vect{\rho}^{t+1}-\vect{\rho}^t\|\le\epsilon\|\vect{\rho}^t\|$ and output $\hat G_k=(\vect{D}\hat{\vect{\rho}})_k$.
\end{enumerate}
The estimate gives $\hat C_{b,k}=\sigma_b^2\hat G_k+\sigma_w^2$ for the detector of Section~\ref{sec:ofdmdet}.

\begin{proposition}[Properties]
\label{prop:ofdmprop}
\begin{enumerate}
\item[(i)] Before clipping, $\hat G^{\rm OLS}_k$ is unbiased with variance $\frac1{c_k}\sum_j\sigma_j^4C_{j,k}^2/(\sum_j\sigma_j^4)^2$.
\item[(ii)] $\hat G^{\rm CT}_k$ is unbiased with variance $\frac1{c_k\Delta^2}\big(C_{1,k}^2/n_1+C_{0,k}^2/n_0\big)$.
\item[(iii)] The CRB for $G_k$ without structure is $1/\omega_k$, and with the structure $\vect{G}=\vect{D}\vect{\rho}$ it is the $k$-th diagonal entry of $\vect{D}(\vect{D}^T\vect{\Omega}\vect{D})^{-1}\vect{D}^T\preceq\vect{\Omega}^{-1}$. If $\omega_k\equiv\omega$, the average over $k$ of the structured CRB equals $L/(K\omega)$.
\item[(iv)] As $S\to\infty$, the ML estimators are consistent and asymptotically efficient, with covariance $\vect{I}(\vect{\rho})^{-1}$ for $\hat{\vect{\rho}}$, whenever $\vect{D}\vect{\rho}>\vect{0}$.
\end{enumerate}
\end{proposition}
\begin{proof}
(i),(ii) $\mathrm{Var}(Z_{k,j})=C_{j,k}^2/c_k$ (exponential for complex, scaled $\chi^2_1$ for real subcarriers), and the $Z_{k,j}$ are independent. (iii) The ordering is the standard inequality between the CRBs of a model and of a restriction of it (a projection argument in the $\vect{\Omega}$-weighted inner product). For $\vect{\Omega}=\omega\vect{I}$, $\vect{D}(\vect{D}^T\vect{D})^{-1}\vect{D}^T$ is an orthogonal projector of rank $L$, whose diagonal averages $L/K$. (iv) Standard asymptotic ML theory for a regular model with independent observations.
\end{proof}

\begin{remark}[Training design]
Since $\partial(\sigma^4/C^2)/\partial\sigma^2=2\sigma^2\sigma_w^2/C^3>0$, with $\sigma_w^2$ known the Fisher information $\omega_k$ is maximized by training with the high level $\sigma_H^2$ only. Unlike the time-domain estimators, no bit transitions are needed; two levels are needed only for the contrast estimator (unknown $\sigma_w^2$). The structure reduces the variance by roughly $L/K$ relative to per-subcarrier estimation.
\end{remark}

\begin{remark}[Cost]
After the DFTs ($O(SN_{\rm c}\log N_{\rm c})$), the moment estimators cost $O(SK)$. If the training variances take the two values $\sigma_L^2$ and $\sigma_H^2$, the score and the information depend on the data only through the $2K$ sample means $\bar Z_{k,b}$, so after one $O(SK)$ pass each scoring iteration of \eqref{eq:scoreRho} costs $O(KL^2)$, independent of $S$ (for a general variance sequence, $O(SK+KL^2)$).
\end{remark}

\subsection{Detector}
\label{sec:ofdmdet}
For a data symbol with DFT outputs $Y_k$, let $Z_k=|Y_k|^2$, $k=0,\dots,N_{\rm c}/2$. For a gain vector $\vect{G}$ (the true one, or the estimate $\hat{\vect{G}}=\vect{D}\hat{\vect{\rho}}$ of Section~\ref{sec:ofdmest}), define
\begin{align}
C_{b,k}&=\sigma_b^2G_k+\sigma_w^2,\qquad r_k=\frac{C_{1,k}}{C_{0,k}},\\
w_k&=\frac1{C_{0,k}}-\frac1{C_{1,k}}>0.
\end{align}
Subtracting the log-likelihoods of Section~\ref{sec:ofdmform} for $b=1$ and $b=0$ gives the log-likelihood ratio
\begin{equation}
\Lambda=\sum_{k=0}^{N_{\rm c}/2}c_k\big[w_kZ_k-\ln r_k\big],
\label{eq:llr}
\end{equation}
and the detector decides $\hat b=1$ if $\Lambda>0$ and $\hat b=0$ otherwise (equiprobable bits; for priors $\pi_0,\pi_1$ the threshold becomes $\ln(\pi_0/\pi_1)$). Equivalently,
\begin{equation}
\sum_{k=0}^{N_{\rm c}/2}c_kw_kZ_k\ \underset{\hat b=0}{\overset{\hat b=1}{\gtrless}}\ \sum_{k=0}^{N_{\rm c}/2}c_k\ln r_k.
\end{equation}

\begin{enumerate}
\item[] \textbf{Algorithm NOFDM-Det:}
\item[1.] From $\hat{\vect{G}}$, compute $\hat C_{b,k}$, $\hat r_k$, $\hat w_k$ once per frame.
\item[2.] For each OFDM symbol: remove the CP, take the DFT, and form $Z_k=|Y_k|^2$.
\item[3.] Compute $\hat\Lambda=\sum_kc_k[\hat w_kZ_k-\ln\hat r_k]$ and decide $\hat b=\mathbf{1}\{\hat\Lambda>0\}$.
\end{enumerate}

\begin{proposition}[Optimality]
\label{prop:ofdmopt}
For known $\vect{G}$ and equiprobable bits, the rule \eqref{eq:llr} is the ML detector and minimizes the BEP among all detectors based on $\vect{Y}$.
\end{proposition}
\begin{proof}
By Section~\ref{sec:ofdmtx}, $\{Y_k\}$ are independent given $b$, and \eqref{eq:llr} is the log-likelihood ratio; the likelihood-ratio test minimizes the error probability.
\end{proof}

\begin{remark}
The detector is noncoherent (only $|Y_k|^2$ is used, no channel phase) and needs no decision feedback or trellis, since the CP removes ISI. The weights $w_k$ increase with $G_k$ and favor strong subcarriers. For equal weights it reduces to the energy detector $\sum_kc_kZ_k\gtrless$ threshold. The cost is $O(N_{\rm c}\log N_{\rm c})$ per bit.
\end{remark}

\subsection{BEP Analysis}
\label{sec:ofdmbep}
Condition on the bit $b$. Then $Z_k=C_{b,k}E_k$ with independent $E_k$, where $E_k\sim\mathrm{Exp}(1)$ for the complex subcarriers ($c_k=1$) and $E_k\sim\chi^2_1$ for the real ones ($c_k=\tfrac12$). Let $D=\sum_kc_k[w_kZ_k-\ln r_k]$ be the statistic \eqref{eq:llr} with the true $\vect{G}$, so that $D=\ln(p_1/p_0)$, and note
\begin{equation}
w_kC_{0,k}=1-\frac1{r_k},\qquad w_kC_{1,k}=r_k-1.
\end{equation}

\begin{proposition}[Exact BEP and bounds]
\label{prop:bep}
\begin{enumerate}
\item[(a)] The cumulant generating function of $D$ given $b$ is
\begin{equation}
\psi_b(t)=-\sum_{k}c_k\Big[\ln\!\big(1-tw_kC_{b,k}\big)+t\ln r_k\Big].
\end{equation}
\item[(b)] The exact BEP is $P_e=\tfrac12\big(P_{e|0}+P_{e|1}\big)$ with
\begin{align}
P_{e|0}&=\frac12+\frac1\pi\int_0^\infty\frac{\mathrm{Im}\{e^{\psi_0(j\omega)}\}}{\omega}\,d\omega,\\
P_{e|1}&=\frac12-\frac1\pi\int_0^\infty\frac{\mathrm{Im}\{e^{\psi_1(j\omega)}\}}{\omega}\,d\omega.
\end{align}
\item[(c)] (Chernoff bound) With $f_k(t)=r_k^{1-t}/\big((1-t)r_k+t\big)$,
\begin{equation}
P_e\le\frac12\min_{t\in[0,1]}\prod_kf_k(t)^{c_k},
\end{equation}
and $t=\tfrac12$ gives the Bhattacharyya bound $\tfrac12\prod_k\big[2\sqrt{r_k}/(1+r_k)\big]^{c_k}$.
\end{enumerate}
\end{proposition}
\begin{proof}
(a) For a complex subcarrier, $\E\{e^{sZ}\}=(1-sC)^{-1}$; for a real one, $(1-2sC)^{-1/2}$. With $s=tc_kw_k$ both equal $(1-tw_kC_{b,k})^{-c_k}$, and the term $-tc_k\ln r_k$ comes from the constant. (b) $D$ is continuous with characteristic function $e^{\psi_b(j\omega)}$; apply the Gil--Pelaez inversion to $\Pr\{D>0\}$ and $\Pr\{D<0\}=1-\Pr\{D>0\}$. (c) Since $D=\ln(p_1/p_0)$, $P_e=\frac12\int\min(p_0,p_1)\le\frac12\int p_0^{1-t}p_1^{t}=\frac12e^{\psi_0(t)}$, and $\psi_0(t)=\sum_kc_k\ln f_k(t)$ by $w_kC_{0,k}=1-1/r_k$.
\end{proof}

\begin{proposition}[Asymptotic regimes]
\label{prop:asym}
Let $\Delta=\sigma_H^2-\sigma_L^2$, $r_\infty=\sigma_H^2/\sigma_L^2$, and $N_{\rm eff}=\sum_{k:\,G_k>0}c_k$ (equal to $N_{\rm c}/2$ if no subcarrier is null).
\begin{enumerate}
\item[(a)] \emph{High SNR.} As $\sigma_w^2\to0$, $r_k\to r_\infty$ for $G_k>0$ and $r_k\to1$ for $G_k=0$. The BEP saturates at an intrinsic floor $P_\infty$ that depends on the channel only through $N_{\rm eff}$, and the Bhattacharyya bound converges to
\begin{equation}
\frac12\Big(\frac{2\sqrt{r_\infty}}{1+r_\infty}\Big)^{N_{\rm eff}}.
\end{equation}
\item[(b)] \emph{Low SNR.} As $\sigma_w^2\to\infty$, with $\vect{\rho}$ the autocorrelation of $\vect{h}$ and $N_{\rm c}\ge2L-1$,
\begin{equation}
-\ln\prod_kf_k(\tfrac12)^{c_k}\ \simeq\ \frac{d_W^2}{8},
\end{equation}
\begin{equation}
d_W^2=\frac{\Delta^2N_{\rm c}\big(\rho_0^2+2\sum_{d=1}^{L-1}\rho_d^2\big)}{2\sigma_w^4},
\end{equation}
and $P_e\approx Q(d_W/2)$. The equal-weight energy detector has $d_E^2=\Delta^2N_{\rm c}\rho_0^2/(2\sigma_w^4)$, so
\begin{equation}
\frac{d_W^2}{d_E^2}=\kappa\triangleq1+2\sum_{d=1}^{L-1}\Big(\frac{\rho_d}{\rho_0}\Big)^2\ge1,
\end{equation}
with equality iff $\rho_d=0$ for $d\ge1$ (a flat channel).
\end{enumerate}
\end{proposition}
\begin{proof}
(a) $2\sqrt r/(1+r)$ is decreasing in $r>1$, so the bound decreases to the stated limit; $\sum_kc_k=N_{\rm c}/2$. (b) For $\delta_k=r_k-1\to0$, $\ln f_k(\frac12)=\frac12\ln r_k-\ln\frac{1+r_k}2\simeq-\delta_k^2/8$ and $\delta_k\simeq\Delta G_k/\sigma_w^2$. By Parseval, $\sum_kc_kG_k^2=\frac12\sum_{k=0}^{N_{\rm c}-1}G_k^2=\frac{N_{\rm c}}2\big(\rho_0^2+2\sum_{d\ge1}\rho_d^2\big)$, which gives $d_W^2$. For the energy detector $\sum_kc_kZ_k$, the mean separation is $\Delta\sum_kc_kG_k=\Delta N_{\rm c}\rho_0/2$ and the variance is $\simeq\sigma_w^4N_{\rm c}/2$, so $d_E^2$ follows.
\end{proof}

\begin{remark}[Gaussian approximation]
With $\mu_b=\sum_kc_k[w_kC_{b,k}-\ln r_k]$ and $\sigma_b^2=\sum_kc_kw_k^2C_{b,k}^2$ (the exact mean and variance of $D$ given $b$),
\begin{equation}
P_e\approx\frac12\Big[Q\Big(-\frac{\mu_0}{\sigma_0}\Big)+Q\Big(\frac{\mu_1}{\sigma_1}\Big)\Big],
\end{equation}
which is accurate when the number of effective degrees of freedom $N_{\rm eff}$ is large.
\end{remark}

\begin{remark}[Numerical evaluation]
The integrals in Proposition~\ref{prop:bep}(b) are smooth, but their numerical accuracy limits the BEP values that can be resolved (about $10^{-4}$ with a plain trapezoid rule). For smaller BEP, use the Chernoff bound or a saddlepoint approximation of $\psi_b$.
\end{remark}

\begin{proposition}[Effect of channel estimation]
\label{prop:plugin}
Let $\hat{\vect{G}}>\vect{0}$ be estimated from the training symbols (independent of the data symbol), and let $P_e(\hat{\vect{G}})$ denote the BEP of the detector built from $\hat{\vect{G}}$ when the true gains are $\vect{G}$.
\begin{enumerate}
\item[(a)] $P_e(\hat{\vect{G}})$ is given by Proposition~\ref{prop:bep}(a)--(b) with the statistic's $(\hat w_k,\ln\hat r_k)$ in place of $(w_k,\ln r_k)$ and the true $C_{b,k}$ in the distribution:
\begin{equation}
\hat\psi_b(t)=-\sum_kc_k\Big[\ln\!\big(1-t\hat w_kC_{b,k}\big)+t\ln\hat r_k\Big].
\end{equation}
\item[(b)] $P_e(\hat{\vect{G}})\ge P_e(\vect{G})$, with equality at $\hat{\vect{G}}=\vect{G}$, so the gradient of $P_e$ vanishes at $\vect{G}$. For an estimator with bias and covariance of order $1/S$,
\begin{equation}
\E\{P_e(\hat{\vect{G}})\}-P_e(\vect{G})\approx\frac12\tr\!\big(\nabla^2P_e\,\vect{\Sigma}_{\hat G}\big)=O\!\Big(\frac1S\Big),
\end{equation}
where $\vect{\Sigma}_{\hat G}=\vect{D}(\vect{D}^T\vect{\Omega}\vect{D})^{-1}\vect{D}^T$ for the ML estimator of Section~\ref{sec:ofdmest}, and $\nabla^2P_e$ is evaluated at $\vect{G}$.
\end{enumerate}
\end{proposition}
\begin{proof}
(a) Replace the weights and the offset in $D$ and recompute the cumulant generating function under the true law. (b) By Proposition~\ref{prop:ofdmopt}, the detector with $\hat{\vect{G}}=\vect{G}$ minimizes the BEP over all detectors, in particular over the family indexed by $\hat{\vect{G}}$, so $\vect{G}$ is a minimizer of the smooth function $P_e(\cdot)$ and its gradient vanishes. A second-order Taylor expansion and the asymptotic covariance of Proposition~\ref{prop:ofdmprop}(iv) give the result; bias and covariance both enter only through terms of order $1/S$ since the first-order term vanishes.
\end{proof}
Thus, unlike the estimation MSE, the BEP penalty of channel estimation is of \emph{second order} and decays as $1/S$ in the number of training symbols.

\section{Time-Domain Benchmark}
\label{sec:td}
To quantify what noise-OFDM gains and what its CP costs, this section develops the exact-likelihood receiver for the single-carrier signaling of Section~\ref{sec:model}, valid for any ratio between the symbol duration $T$ and the channel length $L$.

\subsection{Matrix Model and Exact Covariance}
Collect $\vect{y}=[y(0),\dots,y(N-1)]^T$, $\vect{s}$, $\vect{w}$ likewise. Let $\vect{Z}\in\R^{N\times N}$ be the lower shift matrix (ones on the first subdiagonal). Then \eqref{eq:rx} reads
\begin{align}
\vect{y}&=\vect{H}\vect{s}+\vect{w},\label{eq:matrix}\\
\vect{H}&=\sum_{i=0}^{L-1}h_i\vect{Z}^{\,i},
\end{align}
where $\vect{H}$ is the lower-triangular Toeplitz convolution matrix of $\vect{h}$. Let $\vect{\Lambda}(\vect{b})=\diag\big(\sigma_s^2(0),\dots,\sigma_s^2(N-1)\big)$, which is linear in the bit-dependent variances. Conditioned on $\vect{b}$ and $\vect{h}$, $\vect{y}$ is exactly zero-mean Gaussian,
\begin{align}
\vect{y}\,\big|\,\vect{b},\vect{h}&\sim\N\big(\vect{0},\vect{C}(\vect{b},\vect{h})\big),\label{eq:cov}\\
\vect{C}(\vect{b},\vect{h})&=\vect{H}\vect{\Lambda}(\vect{b})\vect{H}^T+\sigma_w^2\vect{I}_N.
\end{align}

\begin{lemma}[Structure of $\vect{C}$]
\label{lem:structure}
For $k\ge k'$ and $d=k-k'$,
\begin{equation}
[\vect{C}]_{k,k'}=\sum_{i=d}^{L-1}h_i\,h_{i-d}\,\sigma_s^2(k-i) +\sigma_w^2\,\delta_{d,0},
\label{eq:entries}
\end{equation}
so $\vect{C}$ is symmetric and banded with bandwidth $L-1$. Its diagonal depends on $\vect{h}$ only through the tap powers $r_i\triangleq h_i^2$,
\begin{equation}
C_k(\vect{r})\triangleq[\vect{C}]_{k,k} =\sum_{i=0}^{L-1}r_i\,\sigma_s^2(k-i)+\sigma_w^2,
\label{eq:diag}
\end{equation}
whereas the off-diagonal entries depend on the products $h_ih_j$. Away from bit transitions, where $\sigma_s^2(k-i)\equiv\sigma_b^2$ for all $i$ in the sum, \eqref{eq:entries} reduces to $\sigma_b^2\rho_d+\sigma_w^2\delta_{d,0}$ with the channel autocorrelation
\begin{equation}
\rho_d\triangleq\sum_{i=0}^{L-1-d}h_i\,h_{i+d},\qquad d=0,\dots,L-1.
\end{equation}
\end{lemma}

\begin{remark}
The QML estimator of~\cite{zayyani2026qml} uses only the marginals $y(k)\sim\N(0,C_k(\vect{r}))$ of \eqref{eq:diag}. It therefore (i) identifies $\vect{r}$ rather than $\vect{h}$, (ii) ignores the off-diagonal entries of $\vect{C}$ in \eqref{eq:entries}, and (iii) requires a sandwich covariance~\cite{white1982} to quantify the resulting misspecification.
\end{remark}

\subsection{Operating Regimes}
\label{sec:regimes}
Define the ISI memory in symbols
\begin{equation}
m\triangleq\left\lceil\frac{L-1}{T}\right\rceil,
\end{equation}
i.e., the number of previous bits that can influence a received sample. Table~\ref{tab:regimes} summarizes the regimes.

\begin{table}[t]
\centering
\caption{Operating regimes in terms of $T$ and $L$}
\label{tab:regimes}
\small
\begin{tabular}{@{}p{0.95in}p{0.55in}p{1.6in}@{}}
\toprule
Regime & $m$ & ISI affects \\
\midrule
Slow, $T\gg L$ & $1$ & first $L-1$ samples of each bit \\
Medium, $T\approx L$ & $1$--$2$ & a large part of each bit \\
Fast, $T\ll L$ & $\gg 1$ & every sample \\
\bottomrule
\end{tabular}
\end{table}

The slow regime is the setting of~\cite{zayyani2026qml}; the benchmark developed here targets all regimes.

\subsection{Exact Frame Likelihood}
Let $\widehat{\vect{S}}=\frac{1}{N_r}\sum_{q=1}^{N_r}\vect{y}^{(q)}\vect{y}^{(q)T}$ be the sample covariance of the training observations. By \eqref{eq:cov}, writing $\vect{C}(\vect{h})\triangleq\vect{C}(\vect{b}^{\rm tr},\vect{h})$, the exact log-likelihood of $\vect{h}$, up to a constant, is
\begin{equation}
\ell_{\rm E}(\vect{h})=-\frac{N_r}{2}\Big[\ln\det\vect{C}(\vect{h}) +\tr\!\big(\vect{C}(\vect{h})^{-1}\widehat{\vect{S}}\big)\Big].
\label{eq:exactLL}
\end{equation}
The quasi-likelihood of~\cite{zayyani2026qml}, which keeps only the diagonal of $\vect{C}$, is
\begin{equation}
\ell_{\rm Q}(\vect{r})=-\frac{N_r}{2}\sum_{k=0}^{N-1}\Big[\ln C_k(\vect{r}) +\frac{\widehat{S}_{kk}}{C_k(\vect{r})}\Big].
\end{equation}
Since $\vect{C}$ is banded, $\ell_{\rm E}$ can be evaluated in $O(NL^2)$ operations with a banded Cholesky factorization.

\subsection{Problem P1: Channel Estimation}
\begin{quote}
\textbf{(P1)} Given $\{\vect{y}^{(q)}\}_{q=1}^{N_r}$ i.i.d.\ $\N(\vect{0},\vect{C}(\vect{b}^{\rm tr},\vect{h}))$ with known $\vect{b}^{\rm tr},\sigma_L^2,\sigma_H^2,\sigma_w^2$, estimate $\vect{h}$ (or $\vect{r}$) for arbitrary $T$ and $L$.
\end{quote}
Since $\vect{h}$ and $-\vect{h}$ produce the same law of $\vect{y}$, only $\vect{h}$ up to a global sign is identifiable. The estimation error is measured by
\begin{align}
\mathrm{MSE}_{\vect{h}}&=\E\Big\{\tfrac{1}{L}\min_{\pm}\|\vect{h}\mp\hat{\vect{h}}\|^2\Big\},\\
\mathrm{MSE}_{\vect{r}}&=\E\Big\{\tfrac{1}{L}\|\vect{r}-\hat{\vect{r}}\|^2\Big\}.
\end{align}
The exact ML estimator is $\hat{\vect{h}}_{\rm ML}=\arg\max_{\vect{h}}\ell_{\rm E}(\vect{h})$. With $\partial\vect{C}/\partial h_i=\vect{Z}^{i}\vect{\Lambda}\vect{H}^T+\vect{H}\vect{\Lambda}(\vect{Z}^{i})^T$, the Fisher information~\cite{kay1993} is
\begin{equation}
[\vect{I}(\vect{h})]_{ij}=\frac{N_r}{2}\,\tr\!\Big(\vect{C}^{-1}\frac{\partial\vect{C}}{\partial h_i} \vect{C}^{-1}\frac{\partial\vect{C}}{\partial h_j}\Big).
\label{eq:FIM}
\end{equation}

Identifiability of $\vect{h}$ from the exact likelihood and the resulting nonsingularity of \eqref{eq:FIM} are established in Section~\ref{sec:ident}.

\subsection{Problem P2: Detection under ISI}
\begin{quote}
\textbf{(P2)} Given $\vect{y}^{\rm d}$ and an estimate $\hat{\vect{h}}$, detect $\vect{b}\in\{0,1\}^{K_d}$ for arbitrary $T$ and $L$.
\end{quote}
The ML sequence detector is
\begin{equation}
\hat{\vect{b}}=\arg\max_{\vect{b}\in\{0,1\}^{K_d}}\Big[-\tfrac12\ln\det\vect{C}(\vect{b},\hat{\vect{h}}) -\tfrac12\vect{y}^{{\rm d}T}\vect{C}(\vect{b},\hat{\vect{h}})^{-1}\vect{y}^{\rm d}\Big],
\label{eq:MLseq}
\end{equation}
with performance measured by the bit error probability (BEP) $P_e=\Pr\{\hat b_k\ne b_k\}$. The search in \eqref{eq:MLseq} is exponential in $K_d$, and the likelihood does not factor over a finite-state trellis because the covariance couples all samples within the band. The detector design problem is to find low-complexity detectors, with complexity governed by $m$, that approach \eqref{eq:MLseq}. For $T\gg L$ and $m=1$, the problem reduces to the threshold detector of~\cite{zayyani2026qml}, which uses only $\sum_i\hat r_i$.

\subsection{Identifiability Analysis}
\label{sec:ident}
This section determines when $\vect{h}$ is identifiable from the exact covariance, i.e., when $\vect{C}(\vect{b}^{\rm tr},\vect{h})$ determines $\vect{h}$. This is the asymptotic ($N_r\to\infty$) requirement for exact ML; finite-$N_r$ behavior is governed by the Fisher information \eqref{eq:FIM}.

\subsubsection{Lifting and Lag Decoupling}
Let $\vect{P}\triangleq\vect{h}\vect{h}^T$, with entries $P_{ij}=h_ih_j$. By \eqref{eq:entries}, $\vect{C}-\sigma_w^2\vect{I}$ is \emph{linear} in $\vect{P}$:
\begin{equation}
[\vect{C}]_{k,k'}-\sigma_w^2\delta_{k,k'}=\sum_{i-j=k-k'}\sigma_s^2(k-i) P_{ij}.
\end{equation}
For $d=0,\dots,L-1$ define the $d$-th diagonal of $\vect{P}$ and the $d$-th covariance lag,
\begin{align}
p^{(d)}_j&\triangleq h_{j+d}\,h_j, & j&=0,\dots,L-1-d,\\
c^{(d)}_n&\triangleq[\vect{C}]_{n+d,\,n}-\sigma_w^2\delta_{d,0}, & n&=0,\dots,N-1-d.
\end{align}

\begin{lemma}[Lag decoupling]
\label{lem:lag}
For every $d$,
\begin{align}
\vect{c}^{(d)}&=\vect{\Sigma}^{(d)}\vect{p}^{(d)},\label{eq:lag}\\
[\vect{\Sigma}^{(d)}]_{n,j}&=\sigma_s^2(n-j),
\end{align}
with $\vect{\Sigma}^{(d)}\in\R^{(N-d)\times(L-d)}$, which is the leading $(N-d)\times(L-d)$ submatrix of the matrix $\vect{\Sigma}$ of~\cite{zayyani2026qml}.
\end{lemma}
\begin{proof}
Set $k=n+d$, $k'=n$, and $i=j+d$ in \eqref{eq:entries}.
\end{proof}

For $d=0$, \eqref{eq:lag} is the tap-power system of~\cite{zayyani2026qml} ($\vect{p}^{(0)}=\vect{r}$). The off-diagonal lags $d\ge1$ add $L-1$ further linear inverse problems of the same form for the products $h_{j+d}h_j$.

\subsubsection{Zero-Padded Training}
\begin{proposition}[Identifiability with zero padding]
\label{prop:ident}
Under the zero-padding convention of Section~\ref{sec:frame}, assume $N\ge L$ and $\sigma_s^2(0)>0$. Then, for \emph{any} training sequence and any $\sigma_L^2,\sigma_H^2>0$ (in particular, with or without bit transitions, and even if $\sigma_L^2=\sigma_H^2$), and for all $\vect{h},\vect{h}'\in\R^L$,
\begin{equation}
\vect{C}(\vect{h})=\vect{C}(\vect{h}')
\iff\vect{h}'=\pm\vect{h}.
\end{equation}
\end{proposition}
\begin{proof}
Let $\vect{C}(\vect{h})=\vect{C}(\vect{h}')$. Then $\vect{c}^{(d)}=\vect{c}'^{(d)}$ for all $d$, so $\vect{\Sigma}^{(d)}(\vect{p}^{(d)}-\vect{p}'^{(d)})=\vect{0}$ by \eqref{eq:lag}. The leading $(L-d)\times(L-d)$ block of $\vect{\Sigma}^{(d)}$ has entries $\sigma_s^2(n-j)$, which vanish for $n<j$ and equal $\sigma_s^2(0)>0$ on the diagonal. It is lower triangular with determinant $\sigma_s^2(0)^{L-d}>0$, hence $\vect{\Sigma}^{(d)}$ has full column rank (this needs $N-d\ge L-d$) and $\vect{p}^{(d)}=\vect{p}'^{(d)}$ for all $d$. Therefore $\vect{h}\vect{h}^T=\vect{h}'\vect{h}'^T$. If $\vect{h}=\vect{0}$ then $\vect{h}'=\vect{0}$; otherwise the two rank-one matrices share the column space, so $\vect{h}'=\alpha\vect{h}$ with $\alpha^2=1$. The converse is immediate since $\vect{C}$ depends on $\vect{h}$ only through $\vect{P}$.
\end{proof}

\begin{remark}[Constructive recovery]
The proof is constructive. Since $y(d)$ contains the term $h_ds(0)$, the first column of the noise-free covariance gives
\begin{align}
h_0^2&=\frac{[\vect{C}]_{0,0}-\sigma_w^2}{\sigma_s^2(0)},\\
h_dh_0&=\frac{[\vect{C}]_{d,0}}{\sigma_s^2(0)},\quad d\ge1,
\end{align}
so $\vect{h}$ follows up to sign when $h_0\neq0$. The proof of Proposition~\ref{prop:ident} does not require $h_0\neq0$. The statement is asymptotic: it assumes the covariance is known, which holds as $N_r\to\infty$.
\end{remark}

\begin{remark}
Proposition~\ref{prop:ident} strengthens the zero-padding remark in~\cite{zayyani2026qml}, where full column rank of $\vect{\Sigma}$ identifies $\vect{r}$. The transition condition is needed only when the observation window starts mid-transmission (Section~\ref{sec:steady}).
\end{remark}

\subsubsection{Local Identifiability and Fisher Information}
\begin{corollary}[Nonsingular Fisher information]
\label{cor:fim}
Under the conditions of Proposition~\ref{prop:ident}, $\vect{I}(\vect{h})$ in \eqref{eq:FIM} is positive definite for every $\vect{h}\neq\vect{0}$.
\end{corollary}
\begin{proof}
Let $\vect{J}=\partial\,\mathrm{vec}(\vect{C})/\partial\vect{h}$, so $\vect{I}(\vect{h})=\frac{N_r}{2}\vect{J}^T(\vect{C}^{-1}\!\otimes\vect{C}^{-1})\vect{J}$. Since $\vect{C}^{-1}\otimes\vect{C}^{-1}\succ0$, it suffices to show that $\vect{J}$ has full column rank $L$. A perturbation $d\vect{h}$ changes $\vect{P}$ by $d\vect{P}=d\vect{h}\,\vect{h}^T+\vect{h}\,d\vect{h}^T$, and the map $\vect{P}\mapsto\vect{C}-\sigma_w^2\vect{I}$ is linear and injective on symmetric matrices by Lemma~\ref{lem:lag} and the rank argument of Proposition~\ref{prop:ident}. If $d\vect{P}=\vect{0}$, then for any $\vect{x}\perp\vect{h}$ we get $\vect{h}\,(d\vect{h}^T\vect{x})=\vect{0}$, so $d\vect{h}\parallel\vect{h}$, say $d\vect{h}=\alpha\vect{h}$, and then $2\alpha\vect{h}\vect{h}^T=\vect{0}$ gives $\alpha=0$.
\end{proof}
At $\vect{h}=\vect{0}$ the information is singular, as usual at this degenerate point; under any continuous prior on $\vect{h}$ it occurs with probability zero.

\subsubsection{Training Without Zero Padding (Steady-State Windows)}
\label{sec:steady}
If the observation window starts mid-transmission, only rows $k\ge L-1$ are free of the unknown past, and the lag-$d$ system uses the rows $n=L-1-d,\dots,N-1-d$ of $\vect{\Sigma}^{(d)}$ (call the result $\vect{\Sigma}^{(d)}_{\rm w}$, with entries $\sigma_s^2(n-j)$ and $n-j\ge0$ throughout). Full column rank is then a \emph{persistent excitation} condition on the variance sequence.

\begin{proposition}[Steady-state window]
\label{prop:steady}
\begin{enumerate}
\item[(a)] If $\vect{\Sigma}^{(d)}_{\rm w}$ has full column rank $L-d$ for every $d=0,\dots,L-1$, then $\vect{h}$ is identifiable up to sign, as in Proposition~\ref{prop:ident}, and Corollary~\ref{cor:fim} holds.
\item[(b)] Sufficient condition: $T\ge L$ and a bit transition at sample $n_m=mT$ with $\sigma_{b_m}^2\ne\sigma_{b_{m-1}}^2$ and $L\le n_m\le N-L$.
\item[(c)] Necessary-type failure: if the variance sequence is constant on the window, or periodic with period $P\le L-1$, then $\vect{\Sigma}^{(d)}_{\rm w}$ is rank deficient for $d\le L-1-P$ (for constant variance, $P=1$).
\end{enumerate}
\end{proposition}
\begin{proof}
(a) is the proof of Proposition~\ref{prop:ident} with $\vect{\Sigma}^{(d)}$ replaced by $\vect{\Sigma}^{(d)}_{\rm w}$.
(b) Let $a=\sigma_{b_{m-1}}^2$ and $\Delta=\sigma_{b_m}^2-a\neq0$. For $n=n_m+q-1$, $q=0,\dots,L-d$, and $j\le L-d-1$, the indices $n-j$ lie in blocks $m-1$ and $m$ (since $T\ge L$), so row $n$ of $\vect{\Sigma}^{(d)}_{\rm w}$ equals $a\vect{1}+\Delta\vect{e}_q$, where $\vect{e}_q\in\R^{L-d}$ has its first $q$ entries equal to one and $\vect{e}_0=\vect{0}$. These rows lie in the window when $L\le n_m\le N-L$. Subtracting the row $q=0$ yields $\Delta\vect{e}_1,\dots,\Delta\vect{e}_{L-d}$, which form a basis of $\R^{L-d}$.
(c) If the variance sequence is annihilated by $\vect{u}=\delta_0-\delta_P$ (the FIR filter $u_0=1$, $u_P=-1$), then $\vect{\Sigma}^{(d)}_{\rm w}\vect{u}=\vect{0}$ whenever $\vect{u}$ fits in $\R^{L-d}$, i.e., $P\le L-d-1$.
\end{proof}

\begin{remark}[Global ambiguity without excitation]
\label{rem:ambig}
With constant variance $\sigma_b^2$ on a steady-state window, $[\vect{C}]_{k,k'}=\sigma_b^2\rho_{|k-k'|}+\sigma_w^2\delta_{k,k'}$, so $\vect{C}$ depends on $\vect{h}$ only through its autocorrelation $\vect{\rho}$, i.e., through $|H(\omega)|^2$. Any $\vect{h}'$ with the same magnitude response is then indistinguishable; for example, the time-reversed channel $h'_i=h_{L-1-i}$ (for $L=2$, $[h_0,h_1]$ versus $[h_1,h_0]$). Local identifiability may still hold generically (we observed a full-rank Jacobian numerically), so ML has isolated local maxima, but several of them are global. A zero-padded start-up or variance transitions break this phase ambiguity.
\end{remark}

\begin{table}[t]
\centering
\caption{What each receiver identifies}
\label{tab:levels}
\small
\begin{tabular}{@{}p{1.9in}p{1.3in}@{}}
\toprule
Statistic used & Identifies \\
\midrule
Diagonal of $\vect{C}$ (QML~\cite{zayyani2026qml}) & tap powers $\vect{r}$ \\
Steady state, equal variance (noise-OFDM) & autocorrelation $\vect{\rho}$, $|H_k|^2$ \\
Exact $\vect{C}$, nonstationary variance & $\vect{h}$ up to sign \\
\bottomrule
\end{tabular}
\end{table}
The vector $\vect{h}$ determines both $\vect{r}$ and $\vect{\rho}$; the reverse does not hold in general.

\subsubsection{Identifiability Versus Information}
Propositions~\ref{prop:ident} and~\ref{prop:steady} are asymptotic. At finite $N_r$, what matters is the conditioning of \eqref{eq:FIM}. With zero padding and constant variance, the information on the off-diagonal lags (the phase of the channel) comes only from the first $L$ rows of each repetition, whereas each variance transition contributes a further $L$ rows, scaled by the contrast $\Delta=\sigma_H^2-\sigma_L^2$ relative to $\sigma_w^2$. This motivates training sequences with many transitions spaced at least $L$ samples apart; a quantitative design is deferred to Section~\ref{sec:comp}.

\subsection{Estimation Algorithms}
\label{sec:algo}
Throughout, $\vect{C}(\vect{h})\triangleq\vect{C}(\vect{b}^{\rm tr},\vect{h})$ and $v_n\triangleq\sigma_s^2(n)$. All iterative estimators are initialized with the closed-form estimate of Section~\ref{sec:mm}.

\subsubsection{Closed-Form Moment Estimator}
\label{sec:mm}
Proposition~\ref{prop:ident} suggests a closed-form estimator of $\vect{h}$, which generalizes the baseline of~\cite{zayyani2026qml} ($d=0$) to all lags. With $N_r$ training repetitions, form the sample lag correlations
\begin{equation}
\hat c^{(d)}_n=\frac1{N_r}\sum_{q=1}^{N_r}y^{(q)}(n+d)\,y^{(q)}(n) -\sigma_w^2\delta_{d,0},\quad 0\le n\le N-1-d,
\end{equation}
and solve the lag-wise least-squares problems
\begin{equation}
\hat{\vect{p}}^{(d)}=\vect{\Sigma}^{(d)\dagger}\hat{\vect{c}}^{(d)},\quad d=0,\dots,L-1.
\end{equation}
Assemble the symmetric matrix $\hat{\vect{P}}$ with $[\hat{\vect{P}}]_{j+d,j}=[\hat{\vect{P}}]_{j,j+d}=\hat p^{(d)}_j$, take its principal eigenpair $(\hat\lambda,\hat{\vect{u}})$, and set
\begin{equation}
\hat{\vect{h}}_{\rm MM}=\sqrt{\max(\hat\lambda,0)}\;\hat{\vect{u}}
\end{equation}
(up to a global sign).

\begin{proposition}[Moment estimator]
\label{prop:mm}
Under the conditions of Proposition~\ref{prop:ident}:
\begin{enumerate}
\item[(i)] $\E\{\hat{\vect{p}}^{(d)}\}=\vect{p}^{(d)}$ for all $d$; for $d\ge1$ no $\sigma_w^2$ correction is involved.
\item[(ii)] By Isserlis' theorem,
\begin{equation}
\begin{split}
\mathrm{Cov}\big(\hat c^{(d)}_n,\hat c^{(d')}_{n'}\big)=\frac1{N_r}\Big(&[\vect{C}]_{n+d,n'+d'}[\vect{C}]_{n,n'}\\
&+[\vect{C}]_{n+d,n'}[\vect{C}]_{n,n'+d'}\Big).
\end{split}
\end{equation}
\item[(iii)] As $N_r\to\infty$, $\hat{\vect{P}}\to\vect{P}$ almost surely and $\hat{\vect{h}}_{\rm MM}\to\pm\vect{h}$ for $\vect{h}\neq\vect{0}$.
\end{enumerate}
\end{proposition}
\begin{proof}
(i) $\E\{y^{(q)}(n+d)y^{(q)}(n)\}=[\vect{C}]_{n+d,n}$ for every repetition, and $\vect{\Sigma}^{(d)\dagger}\vect{\Sigma}^{(d)}=\vect{I}$ by Proposition~\ref{prop:ident}. (ii) For jointly Gaussian variables, $\mathrm{Cov}(y_ay_b,y_cy_e)=C_{ac}C_{be}+C_{ae}C_{bc}$, divided by $N_r$ for the repetition average. (iii) Almost sure convergence of $\hat{\vect{P}}$ follows from the strong law of large numbers and (i). The matrix $\vect{P}=\vect{h}\vect{h}^T$ has a simple principal eigenvalue $\|\vect{h}\|^2>0$, at which the principal eigenpair is a continuous function of the matrix.
\end{proof}

\subsubsection{Exact ML Estimation}
\label{sec:ml}
The exact ML estimator minimizes the negative log-likelihood \eqref{eq:exactLL} (scaled by $2/N_r$),
\begin{align}
\hat{\vect{h}}_{\rm ML}&=\arg\min_{\vect{h}}\,g(\vect{h}),\\
g(\vect{h})&=\ln\det\vect{C}(\vect{h})+\tr\!\big(\vect{C}(\vect{h})^{-1}\widehat{\vect{S}}\big).
\end{align}

\emph{Evaluation.} $\vect{C}(\vect{h})$ is banded with bandwidth $L-1$, so its Cholesky factor $\vect{G}$ ($\vect{C}=\vect{G}\vect{G}^T$) is lower triangular and banded, and
\begin{align}
\ln\det\vect{C}&=2\sum_{k=0}^{N-1}\ln G_{kk},\\
\tr\!\big(\vect{C}^{-1}\widehat{\vect{S}}\big)&=\frac1{N_r}\sum_{q=1}^{N_r}\big\|\vect{G}^{-1}\vect{y}^{(q)}\big\|^2.
\end{align}
The factorization costs $O(NL^2)$ and each banded solve $O(NL)$.

\begin{lemma}[Gradient]
\label{lem:grad}
Let $\vect{M}=\vect{C}^{-1}-\vect{C}^{-1}\widehat{\vect{S}}\vect{C}^{-1}$. Then, for $i=0,\dots,L-1$,
\begin{equation}
\frac{\partial g}{\partial h_i}=2\sum_{n=0}^{N-1-i}v_n\,[\vect{H}^T\vect{M}]_{n,n+i}.
\label{eq:grad}
\end{equation}
With $\vect{u}^{(q)}=\vect{C}^{-1}\vect{y}^{(q)}$ and $(\vect{H}^T\vect{u})_n=\sum_{a}h_au_{n+a}$,
\begin{equation}
[\vect{H}^T\vect{M}]_{n,n+i}=\sum_{a=0}^{L-1}h_a[\vect{C}^{-1}]_{n+a,n+i} -\frac1{N_r}\sum_{q}(\vect{H}^T\vect{u}^{(q)})_n\,u^{(q)}_{n+i}.
\label{eq:gradterms}
\end{equation}
\end{lemma}
\begin{proof}
$\partial_i\ln\det\vect{C}=\tr(\vect{C}^{-1}\partial_i\vect{C})$ and $\partial_i\tr(\vect{C}^{-1}\widehat{\vect{S}})=-\tr(\vect{C}^{-1}\partial_i\vect{C}\,\vect{C}^{-1}\widehat{\vect{S}})$, so $\partial_ig=\tr(\vect{M}\,\partial_i\vect{C})$ with $\vect{M}$ symmetric. Using $\partial_i\vect{C}=\vect{Z}^{i}\vect{\Lambda}\vect{H}^T+\vect{H}\vect{\Lambda}(\vect{Z}^{i})^T$ and the symmetry of $\vect{M}$, $\partial_ig=2\tr(\vect{M}\vect{Z}^{i}\vect{\Lambda}\vect{H}^T)$. Since $(\vect{Z}^{i})_{k,n}=\delta_{k,n+i}$, this equals \eqref{eq:grad}. \eqref{eq:gradterms} follows by expanding $\vect{M}$.
\end{proof}
The entries $[\vect{C}^{-1}]_{n+a,n+i}$ needed in \eqref{eq:gradterms} lie within the band $|l-m|\le L-1$ and are obtained by selected inversion of the banded matrix (Takahashi recursion) in $O(NL^2)$. One evaluation of $g$ and of $\nabla g$ therefore costs $O(NL^2+N_rNL)$.

\begin{enumerate}
\item[] \textbf{Algorithm ML:}
\item[1.] Initialize $\vect{h}^{0}=\hat{\vect{h}}_{\rm MM}$.
\item[2.] Compute $g(\vect{h}^t)$ and $\nabla g(\vect{h}^t)$ by the banded Cholesky factor and \eqref{eq:grad}--\eqref{eq:gradterms}.
\item[3.] Compute a quasi-Newton (BFGS) direction $\vect{d}^t$ and a step $\mu_t$ by Armijo backtracking; set $\vect{h}^{t+1}=\vect{h}^t+\mu_t\vect{d}^t$.
\item[4.] Stop when $\|\nabla g\|\le\epsilon$ or the relative decrease of $g$ is below a tolerance.
\end{enumerate}

\begin{remark}[Fisher scoring and CRB]
Replacing the BFGS direction by $\vect{d}^t=-\tilde{\vect{I}}(\vect{h}^t)^{-1}\nabla g(\vect{h}^t)$, with $\tilde{\vect{I}}=\frac{2}{N_r}\vect{I}$ from \eqref{eq:FIM}, gives Fisher scoring with fast local convergence; at convergence, $\vect{I}(\hat{\vect{h}})^{-1}$ is the CRB. Since $g$ is not convex, the initialization matters. The global sign of $\vect{h}$ does not affect $g$. By Proposition~\ref{prop:ident} and Corollary~\ref{cor:fim}, standard asymptotic ML theory (regularity conditions to be verified) gives consistency up to sign and asymptotic covariance $\vect{I}(\vect{h})^{-1}$.
\end{remark}

\subsubsection{EM Algorithm}
\label{sec:em}
EM avoids gradients and step sizes by treating the transmitted noise samples as latent variables. For each repetition, let $\vect{x}_k=[s(k),s(k-1),\dots,s(k-L+1)]^T$. The model \eqref{eq:rx} is the linear Gaussian state-space model
\begin{align}
\vect{x}_k&=\vect{F}\vect{x}_{k-1}+\vect{e}_1s(k),\quad \vect{x}_{-1}=\vect{0},\\
y(k)&=\vect{h}^T\vect{x}_k+w(k),
\end{align}
where $\vect{F}\in\R^{L\times L}$ has ones on the first subdiagonal, $\vect{e}_1$ is the first canonical vector, and $s(k)\sim\N(0,v_k)$ with known $v_k$. Given $\vect{x}_k$, the observation is linear in $\vect{h}$, so, with $\E_t\{\cdot\}=\E\{\cdot\,|\,\vect{y}^{(q)};\vect{h}^t\}$,
\begin{equation}
Q(\vect{h}|\vect{h}^t)=-\frac1{2\sigma_w^2}\sum_{q=1}^{N_r}\sum_{k=0}^{N-1}\E_t\Big\{\big(y^{(q)}(k) -\vect{h}^T\vect{x}^{(q)}_k\big)^2\Big\}+\mathrm{const}.
\end{equation}

\emph{E-step.} Run the Kalman filter and the Rauch--Tung--Striebel (RTS) smoother with $\vect{h}=\vect{h}^t$. The covariance recursions do not depend on $\vect{y}$, so they are computed once per iteration (with $\vect{P}_{-1|-1}=\vect{0}$):
\begin{align}
\vect{P}_{k|k-1}&=\vect{F}\vect{P}_{k-1|k-1}\vect{F}^T+v_k\vect{e}_1\vect{e}_1^T,\\
S_k&=\vect{h}^T\vect{P}_{k|k-1}\vect{h}+\sigma_w^2,\\
\vect{K}_k&=\vect{P}_{k|k-1}\vect{h}/S_k,\\
\vect{P}_{k|k}&=\vect{P}_{k|k-1}-S_k\vect{K}_k\vect{K}_k^T,
\end{align}
and, for $k=N-2,\dots,0$,
\begin{align}
\vect{J}_k&=\vect{P}_{k|k}\vect{F}^T\vect{P}_{k+1|k}^{\dagger},\\
\vect{P}_{k|N}&=\vect{P}_{k|k}\notag\\
&\quad+\vect{J}_k(\vect{P}_{k+1|N}-\vect{P}_{k+1|k})\vect{J}_k^T,
\end{align}
with $\vect{P}_{N-1|N}=\vect{P}_{N-1|N-1}$. For each repetition, the means follow the filter,
\begin{align}
\hat{\vect{x}}_{k|k-1}&=\vect{F}\hat{\vect{x}}_{k-1|k-1},\\
e_k&=y(k)-\vect{h}^T\hat{\vect{x}}_{k|k-1},\\
\hat{\vect{x}}_{k|k}&=\hat{\vect{x}}_{k|k-1}+\vect{K}_ke_k,
\end{align}
and the smoother,
\begin{equation}
\hat{\vect{x}}_{k|N}=\hat{\vect{x}}_{k|k}+\vect{J}_k\big(\hat{\vect{x}}_{k+1|N} -\hat{\vect{x}}_{k+1|k}\big),
\end{equation}
with $\hat{\vect{x}}_{N-1|N}=\hat{\vect{x}}_{N-1|N-1}$. For $k<L-1$ the components $i>k$ of $\vect{x}_k$ are exactly zero, so $\vect{P}_{k+1|k}$ is singular; the pseudoinverse (or the reduced state of dimension $k+1$) handles this.

\emph{M-step.} Minimizing $-Q$ is a least-squares problem with closed-form solution,
\begin{align}
\vect{A}^t&=\sum_{k=0}^{N-1}\Big[N_r\vect{P}_{k|N}+\sum_{q}\hat{\vect{x}}^{(q)}_{k|N}\hat{\vect{x}}^{(q)T}_{k|N}\Big],\\
\vect{b}^t&=\sum_{q}\sum_{k=0}^{N-1}y^{(q)}(k)\,\hat{\vect{x}}^{(q)}_{k|N},\\
\vect{h}^{t+1}&=(\vect{A}^t)^{-1}\vect{b}^t.
\end{align}

\begin{enumerate}
\item[] \textbf{Algorithm EM:}
\item[1.] Initialize $\vect{h}^0=\hat{\vect{h}}_{\rm MM}$.
\item[2.] E-step: compute $\{\vect{P}_{k|N}\}$ once, and $\{\hat{\vect{x}}^{(q)}_{k|N}\}$ for each repetition.
\item[3.] M-step: form $\vect{A}^t,\vect{b}^t$ and solve for $\vect{h}^{t+1}$.
\item[4.] Stop when $\|\vect{h}^{t+1}-\vect{h}^t\|\le\epsilon\|\vect{h}^t\|$.
\end{enumerate}

\begin{proposition}[EM properties]
\label{prop:em}
\begin{enumerate}
\item[(i)] $\ell_{\rm E}(\vect{h}^{t+1})\ge\ell_{\rm E}(\vect{h}^t)$ for all $t$.
\item[(ii)] Under standard regularity conditions, every limit point of $\{\vect{h}^t\}$ is a stationary point of $\ell_{\rm E}$, i.e., a zero of \eqref{eq:grad}.
\item[(iii)] Each iteration costs $O(NL^3+N_rNL^2)$, or $O(NL^2+N_rNL^2)$ if the shift structure of $\vect{F}$ is exploited in the covariance recursion.
\end{enumerate}
\end{proposition}
\begin{proof}
(i) and (ii) are the standard EM guarantees, since $Q$ is the expected complete-data log-likelihood and the complete-data model is a regular exponential family in $(\vect{x}_k)$. (iii) The covariance recursions cost $O(NL^3)$ once per iteration; each repetition needs $N$ matrix--vector products of size $L$.
\end{proof}

\begin{remark}[Equivalent posterior form]
With $\vect{\mu}^{(q)}=\vect{\Lambda}\vect{H}^T\vect{C}^{-1}\vect{y}^{(q)}$ and $\vect{\Gamma}=\vect{\Lambda}-\vect{\Lambda}\vect{H}^T\vect{C}^{-1}\vect{H}\vect{\Lambda}$, the entries of the M-step are $b_i=\sum_q\sum_{n}\mu^{(q)}_ny^{(q)}(n+i)$ and $A_{ij}=\sum_n[N_r\vect{\Gamma}+\sum_q\vect{\mu}^{(q)}\vect{\mu}^{(q)T}]_{n,n+i-j}$ for $i\ge j$, with the sums truncated at $N-1-i$. The state-space form avoids the dense products with $\vect{C}^{-1}$.
\end{remark}

\begin{remark}[ML versus EM]
EM is monotone and needs no step size, but converges linearly and slowly when the information about $\vect{h}$ is weak. ML with BFGS or scoring converges faster near the optimum but needs the gradient \eqref{eq:grad}. A practical choice is a few EM iterations followed by ML refinement. Both converge to stationary points of the same likelihood.
\end{remark}

\subsection{Detectors}
\label{sec:tddet}
We drop the superscript $d$: $\vect{y}$ is the data frame with $N_d=K_dT$ samples, and $\hat{\vect{h}}$ is the estimate from training (plug-in). Because the realizations of the last training samples are unknown, the Kalman initial state for the data frame is $\hat{\vect{x}}_{-1|-1}=\vect{0}$ with
\begin{equation}
\vect{P}_{-1|-1}=\mathrm{diag}\big(\sigma_s^2(-1),\dots,\sigma_s^2(-L)\big),
\end{equation}
where the variances follow from the known preceding training bits. For a candidate bit value $\beta\in\{0,1\}$, the transmit variance is $\sigma_\beta^2$.

\subsubsection{Exact Likelihood by Innovations}
For any candidate sequence $\vect{b}$, run the Kalman filter of Section~\ref{sec:em} with $v_n=\sigma^2_{b_{\lfloor n/T\rfloor}}$ and $\vect{h}=\hat{\vect{h}}$. The log-likelihood in \eqref{eq:MLseq} equals, up to a constant,
\begin{equation}
\ln p(\vect{y}|\vect{b};\hat{\vect{h}})=-\frac12\sum_{n=0}^{N_d-1}\Big[\ln S_n+\frac{e_n^2}{S_n}\Big],
\label{eq:innov}
\end{equation}
since $e_n/\sqrt{S_n}$ is the $n$-th entry of $\vect{G}^{-1}\vect{y}$ for the Cholesky factor of $\vect{C}(\vect{b},\hat{\vect{h}})$. This costs $O(N_dL^2)$ with the shift structure ($O(N_dL^3)$ generically) per candidate. The \emph{branch metric} of bit $k$ for hypothesis $\beta$, with the filter started from a given state $(\hat{\vect{x}},\vect{P})$ at $n=kT$ and run with variance $\sigma_\beta^2$, is
\begin{equation}
\lambda_k(\beta)=-\frac12\sum_{n=kT}^{(k+1)T-1}\Big[\ln S_n+\frac{e_n^2}{S_n}\Big].
\label{eq:branch}
\end{equation}

\subsubsection{Decision-Feedback Kalman Detector}
\begin{enumerate}
\item[] \textbf{Algorithm DF-Kalman:}
\item[1.] Set the state $(\hat{\vect{x}},\vect{P})=(\vect{0},\vect{P}_{-1|-1})$.
\item[2.] For $k=0,\dots,K_d-1$: from the current state, run the filter over the $T$ samples of bit $k$ for $\beta=0$ and $\beta=1$, giving $\lambda_k(0),\lambda_k(1)$.
\item[3.] Decide $\hat b_k=\arg\max_\beta\lambda_k(\beta)$, and continue with the end state of the winning branch.
\end{enumerate}
The cost is $O(2TL^2)$ per bit. The detector uses the past decisions to handle ISI, so it is exact when they are correct, but it (i) suffers from error propagation and (ii) ignores the information on bit $k$ contained in the first $L-1$ samples of the next interval.

\subsubsection{Per-Survivor MLSE}
Let $m=\lceil(L-1)/T\rceil$ be the ISI memory. A sample depends on the current bit and the $m$ previous bits, so we use a trellis with state $(b_{k-m},\dots,b_{k-1})$ ($2^m$ states, initialized with the known preceding bits). Each survivor carries its own path metric $\Gamma$, Kalman state $(\hat{\vect{x}},\vect{P})$, and bit history.
\begin{enumerate}
\item[] \textbf{Algorithm PSP-MLSE:}
\item[1.] For each state and each $\beta\in\{0,1\}$: run the survivor's filter over the $T$ samples of bit $k$ with variance $\sigma_\beta^2$, giving $\lambda_k(\beta)$ and the candidate metric $\Gamma+\lambda_k(\beta)$.
\item[2.] Add--compare--select: the two candidates entering each new state $(b_{k-m+1},\dots,b_k)$ differ in the dropped bit $b_{k-m}$; keep the one with the larger metric, together with its filter state and history.
\item[3.] Release the bit $b_{k-\delta}$ from the best survivor with decision delay $\delta\ge m$ (or trace back at the end of the frame).
\end{enumerate}
The cost is $O(2^{m+1}TL^2)$ per bit. Every survivor uses the exact likelihood \eqref{eq:innov} of its own path, so the only approximation is the merging of paths with the same last $m$ bits; with delayed decisions the detector also uses the tail samples of each bit. The reduced-state variant keeps only the $N_s<2^m$ best survivors, which is useful when $T\ll L$.

\subsubsection{Whittle Spectrally Weighted Detector}
For $T$ large compared with $L$, the samples of one interval are approximately stationary with spectrum $S_{\beta,f}$, and the Gaussian log-likelihood is approximated in the DFT domain (Whittle approximation). Let $\hat H_f=\sum_i\hat h_ie^{-j2\pi fi/T}$ and $I_f=\frac1T\big|\sum_{n=0}^{T-1}y(kT+n)e^{-j2\pi fn/T}\big|^2$. Then
\begin{align}
S_{\beta,f}&=\sigma_\beta^2|\hat H_f|^2+\sigma_w^2,\\
\Lambda_W(\beta)&=-\frac12\sum_{f=0}^{T-1}\Big[\ln S_{\beta,f}+\frac{I_f}{S_{\beta,f}}\Big],
\end{align}
and $\hat b_k=1$ iff $\Lambda_W(1)>\Lambda_W(0)$. Equivalently,
\begin{equation}
\sum_{f=0}^{T-1}w_fI_f\gtrless\sum_{f=0}^{T-1}\ln\frac{S_{1,f}}{S_{0,f}},\quad w_f=\frac1{S_{0,f}}-\frac1{S_{1,f}},
\end{equation}
a spectrally weighted energy detector with weights $w_f\ge0$ that favor frequencies where $|\hat H_f|^2$ is large. If the weights are equal (for example a flat $|\hat H_f|^2$), Parseval's identity $\sum_fI_f=\sum_ny^2$ reduces it to a power comparison, i.e., the energy detector of~\cite{zayyani2026qml} with the ML threshold in place of the midpoint. The neglected ISI from the previous bit affects $O(L)$ samples; as in~\cite{zayyani2026qml}, the first $L-1$ samples may be discarded. The cost is $O(T\log T)$ per bit and no decision feedback is needed.

\section{Complexity and Comparison}
\label{sec:comp}
Table~\ref{tab:complexity} compares the noise-OFDM receiver with the time-domain estimators and detectors of Section~\ref{sec:td}, including the QML estimator and the energy detector of~\cite{zayyani2026qml}. Costs are orders in the number of operations with constants omitted; $N=MT$ is the training length per repetition, $K=N_{\rm c}/2+1$, and $m=\lceil(L-1)/T\rceil$ is the ISI memory.

\begin{table}[t]
\centering
\caption{Complexity of the estimators and detectors}
\label{tab:complexity}
\small
\begin{tabular}{@{}ll@{}}
\toprule
Algorithm & Cost \\
\midrule
\multicolumn{2}{@{}l}{\emph{Channel estimation (time domain)}} \\
Moment estimator & $O(NN_r+NL^2)$ \\
QML~\cite{zayyani2026qml}, per iteration & $O(NL)$ \\
Exact ML, per iteration & $O(NL^2+N_rNL)$ \\
EM, per iteration & $O(NL^3+N_rNL^2)$ \\
\midrule
\multicolumn{2}{@{}l}{\emph{Channel estimation (noise-OFDM)}} \\
DFTs, once & $O(SN_{\rm c}\log N_{\rm c})$ \\
Moment estimators & $O(SK)$ \\
Structured ML, per iteration & $O(KL^2)$ \\
\midrule
\multicolumn{2}{@{}l}{\emph{Detection, per bit}} \\
Energy detector~\cite{zayyani2026qml} & $O(T)$ \\
Whittle (time domain) & $O(T\log T)$ \\
DF-Kalman & $O(TL^2)$ \\
PSP-MLSE & $O(2^{m+1}TL^2)$ \\
Noise-OFDM, $T=N_{\rm c}+N_{\rm cp}$ & $O(N_{\rm c}\log N_{\rm c})$ \\
\bottomrule
\end{tabular}
\end{table}

\textbf{Detection.} At the same number of samples per bit, $T=N_{\rm c}+N_{\rm cp}$, the noise-OFDM detector needs one FFT and a weighted sum, i.e., $O(\log N_{\rm c})$ operations per received sample, independent of $L$ and of the ISI memory $m$. The energy detector of~\cite{zayyani2026qml} costs $O(1)$ per sample and the Whittle detector $O(\log T)$, but both are adequate only for $T\gg L$. The DF-Kalman detector costs $O(L^2)$ per sample and suffers from error propagation. PSP-MLSE costs $O(2^{m+1}L^2)$ per sample, which grows exponentially as $T$ shrinks relative to $L$. For example, for $L=8$ the per-sample orders are about $64$ for DF-Kalman, about $2^3\cdot64=512$ for PSP-MLSE with $T=4$ ($m=2$), and about $\log_2 64=6$ for noise-OFDM with $N_{\rm c}=64$ (constants omitted).

\textbf{Estimation.} The QML estimator of~\cite{zayyani2026qml} costs $O(NL)$ per iteration but identifies only the tap powers; the exact ML and EM estimators identify $\vect{h}$ up to sign at $O(NL^2)$ and $O(NL^3)$ per iteration (times the repetitions). In noise-OFDM, the DFTs are computed once, the moment estimators need one pass over the $S\times K$ statistics, and with two-level training each ML iteration costs only $O(KL^2)$, independent of the number of training symbols. The price is that only the power response $\vect{\rho}$ is estimated, which is all that the noncoherent detector needs.

\textbf{Memory and latency.} The noise-OFDM receiver stores the $K$ weights and one threshold, and decides each bit as soon as its OFDM symbol has been received. DF-Kalman stores one filter state ($O(L^2)$), whereas PSP-MLSE stores $2^m$ survivors, each with its own state and history ($O(2^mL^2)$), and needs a decision delay of at least $m$ symbols.

\textbf{Trade-off.} Noise-OFDM moves the cost from the receiver algorithm to the signaling: it pays the CP overhead $\eta=N_{\rm cp}/(N_{\rm c}+N_{\rm cp})$ and requires $N_{\rm c}\ge2(L-1)$, but its receiver complexity does not depend on the ISI memory. The time-domain receivers have no such overhead, but PSP-MLSE grows exponentially in $m$ when $T\ll L$. For $T\gg L$ ($m=1$) both families are cheap and the energy detector already suffices. The performance side of this trade-off (BER at equal rate) is examined in Sections~\ref{sec:sim2} and~\ref{sec:sim3}.

\section{Simulation Results}
\label{sec:sim}

\subsection{Experiment 1: Channel Estimation}
\label{sec:sim1}
In this experiment, the channel has $L=4$ taps, $\vect{h}=[1,-0.6,0.4,0.25]^T$ ($\|\vect{h}\|^2=1.58$), with $\sigma_L^2=0.01$, $\sigma_H^2=1$ (20~dB power ratio) and $\sigma_w^2=1$. Noise-OFDM uses $N_{\rm c}=64$ subcarriers and a CP of $N_{\rm cp}=L-1=3$ samples. The time-domain receiver uses $T=20$ samples per bit and $M=8$ known training bits (a fixed pattern with a bit transition), i.e., $N=160$ samples per zero-padded repetition. Both families receive the same training budget in samples, $B=N_rN\in\{320,640,1280,2560,5120,10240\}$ with $N_r\in\{2,4,8,16,32,64\}$; noise-OFDM then receives $S=\lfloor B/(N_{\rm c}+N_{\rm cp})\rfloor\in\{4,9,19,38,76,152\}$ symbols, so the CP overhead is already counted. All results are averages over 100 Monte Carlo trials. The errors are normalized: $\|\hat{\vect{G}}-\vect{G}\|^2/\|\vect{G}\|^2$ for the power response, $(\hat\rho_0-\rho_0)^2/\rho_0^2$ for the total gain, and $\|\hat{\vect{r}}-\vect{r}\|^2/\|\vect{r}\|^2$ for the tap powers. For the time-domain estimators, $\hat{\vect{G}}=|\mathrm{FFT}(\hat{\vect{h}})|^2$ on the $N_{\rm c}$-point grid. The estimators are TD-QML, TD-MM, TD-ML and TD-EM (Section~\ref{sec:td}) and NO-Moment, NO-SubML and NO-StructML (Section~\ref{sec:ofdmest}); EM runs at most 100 iterations, ML at most 100 BFGS iterations, and QML at most 3000 projected-gradient iterations. The data were produced by the script \texttt{exp1\_chest.m} (run in GNU Octave). The Cram\'er--Rao bounds (CRBs) are those of \eqref{eq:FIM} for the time-domain model and of Proposition~\ref{prop:ofdmprop}(iii) for noise-OFDM, the latter with half of the symbols at each level.

\begin{figure}[t]
\centering
\begin{tikzpicture}
\begin{axis}[xmode=log,ymode=log,width=0.72\columnwidth,height=0.58\columnwidth,
 xlabel={training samples},ylabel={NMSE of $G_k=|H_k|^2$},grid=major,
 xtick={320,1280,5120},xticklabels={320,1280,5120},
 tick label style={font=\footnotesize},label style={font=\footnotesize},
 legend columns=2,legend style={font=\scriptsize,at={(0.5,-0.17)},anchor=north,draw=none,/tikz/every even column/.append style={column sep=4pt}}]
\addplot[color=blue!70!black,mark=square*,solid,mark size=1.6pt,thick] coordinates {(320,1.0648e+00)(640,4.7399e-01)(1280,1.8103e-01)(2560,9.2705e-02)(5120,4.4175e-02)(10240,2.5042e-02)};
\addlegendentry{TD-MM}
\addplot[color=green!50!black,mark=diamond*,solid,mark size=1.6pt,thick] coordinates {(320,1.2523e-01)(640,6.6296e-02)(1280,3.1005e-02)(2560,1.2994e-02)(5120,6.8039e-03)(10240,4.0629e-03)};
\addlegendentry{TD-ML}
\addplot[color=violet,mark=o,solid,mark size=1.6pt,thick] coordinates {(320,1.2809e-01)(640,6.6258e-02)(1280,3.3311e-02)(2560,1.3267e-02)(5120,6.8167e-03)(10240,4.0622e-03)};
\addlegendentry{TD-EM}
\addplot[color=yellow!60!black,mark=triangle*,dashed,mark size=1.6pt,thick] coordinates {(320,1.0490e+00)(640,4.9029e-01)(1280,2.4593e-01)(2560,1.2576e-01)(5120,6.1009e-02)(10240,3.0590e-02)};
\addlegendentry{NO-Moment}
\addplot[color=cyan!70!black,mark=x,dashed,mark size=1.6pt,thick] coordinates {(320,2.9014e+00)(640,4.9846e-01)(1280,2.5106e-01)(2560,1.2556e-01)(5120,6.0934e-02)(10240,3.0633e-02)};
\addlegendentry{NO-SubML}
\addplot[color=red!80!black,mark=*,dashed,mark size=1.6pt,thick] coordinates {(320,1.4393e-01)(640,5.9010e-02)(1280,2.8168e-02)(2560,1.4043e-02)(5120,6.4231e-03)(10240,3.3620e-03)};
\addlegendentry{NO-StructML}
\addplot[black,solid,no marks,thick] coordinates {(320,1.2046e-01)(640,6.0229e-02)(1280,3.0114e-02)(2560,1.5057e-02)(5120,7.5286e-03)(10240,3.7643e-03)};
\addlegendentry{CRB time-domain}
\addplot[black,dashed,no marks,thick] coordinates {(320,1.2262e-01)(640,5.4498e-02)(1280,2.5815e-02)(2560,1.2908e-02)(5120,6.4538e-03)(10240,3.2269e-03)};
\addlegendentry{CRB noise-OFDM (struct.)}
\addplot[black,dotted,no marks,thick] coordinates {(320,1.1188e+00)(640,4.9726e-01)(1280,2.3554e-01)(2560,1.1777e-01)(5120,5.8886e-02)(10240,2.9443e-02)};
\addlegendentry{CRB noise-OFDM (per subc.)}
\end{axis}
\end{tikzpicture}
\caption{Experiment 1: NMSE of the power response $G_k=|H_k|^2$ versus the number of training samples (100 trials). TD-QML is not shown because it estimates only the tap powers.}
\label{fig:sim_G}
\end{figure}
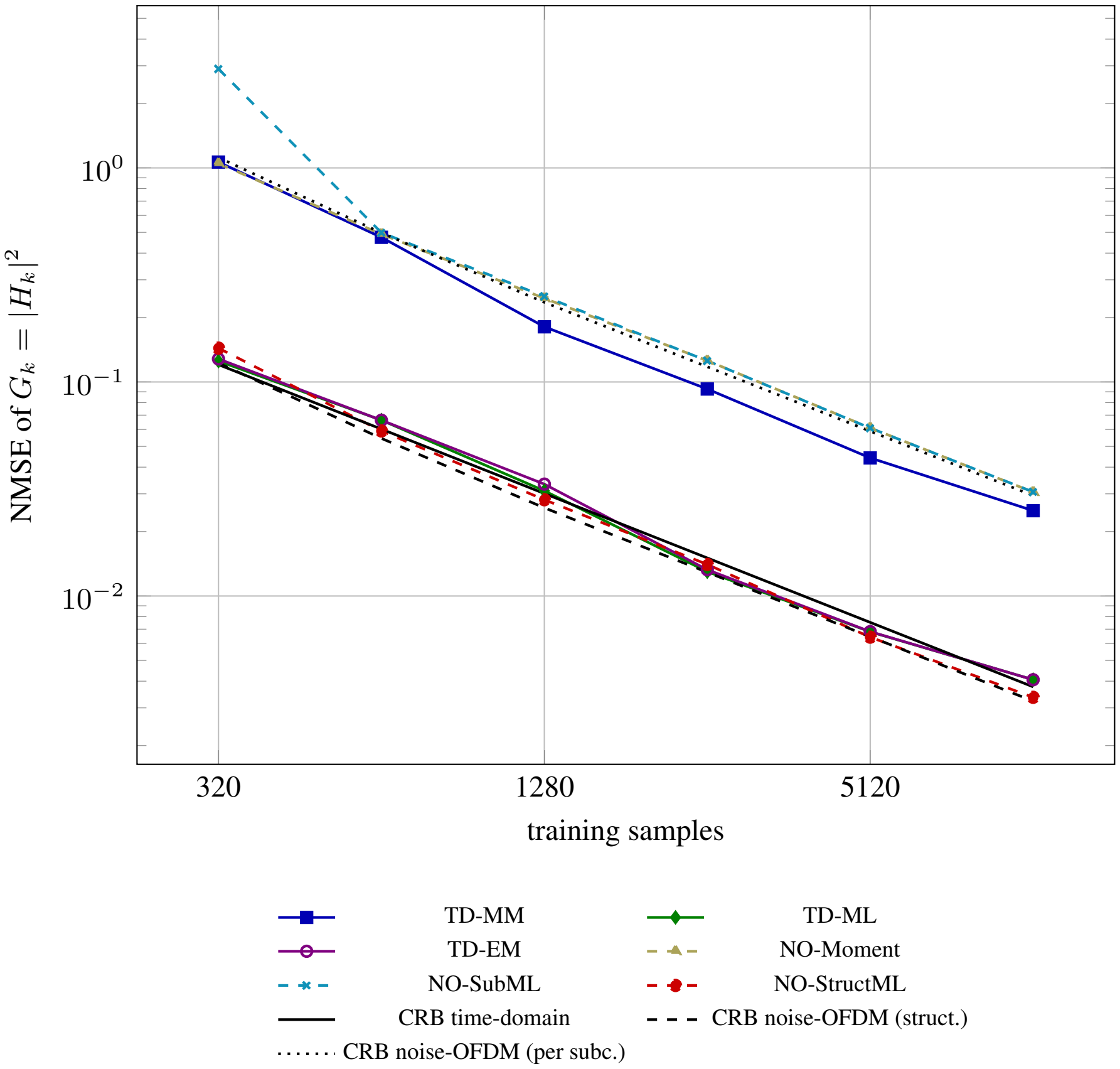

Figure~\ref{fig:sim_G} shows the power response. The exact ML and EM estimators follow the time-domain CRB (at $B=10240$: NMSE $4.1\times10^{-3}$ against a CRB of $3.8\times10^{-3}$). The structured noise-OFDM ML estimator follows its own CRB ($3.4\times10^{-3}$ against $3.2\times10^{-3}$) and is comparable to exact time-domain ML at equal budget: the ratio of the two NMSEs lies between $0.83$ and $1.15$ over the six budgets (the structured ML is higher at $B=320$ and $B=2560$ and lower at the other four). The per-subcarrier estimators (NO-Moment and NO-SubML) are about $9$ times worse than the structured ML at $B=10240$, which agrees with the variance reduction $K/L\approx8$ predicted by Proposition~\ref{prop:ofdmprop}(iii); they approach the per-subcarrier CRB ($3.1\times10^{-2}$ against $2.9\times10^{-2}$). The closed-form time-domain estimator TD-MM is far less accurate than TD-ML ($2.5\times10^{-2}$ against $4.1\times10^{-3}$) and serves as an initializer rather than a final estimator. With only $S=4$ symbols, the per-subcarrier ML is unreliable (NMSE $2.9$, against $1.05$ for the moment estimator), whereas the structured ML remains stable ($0.14$).

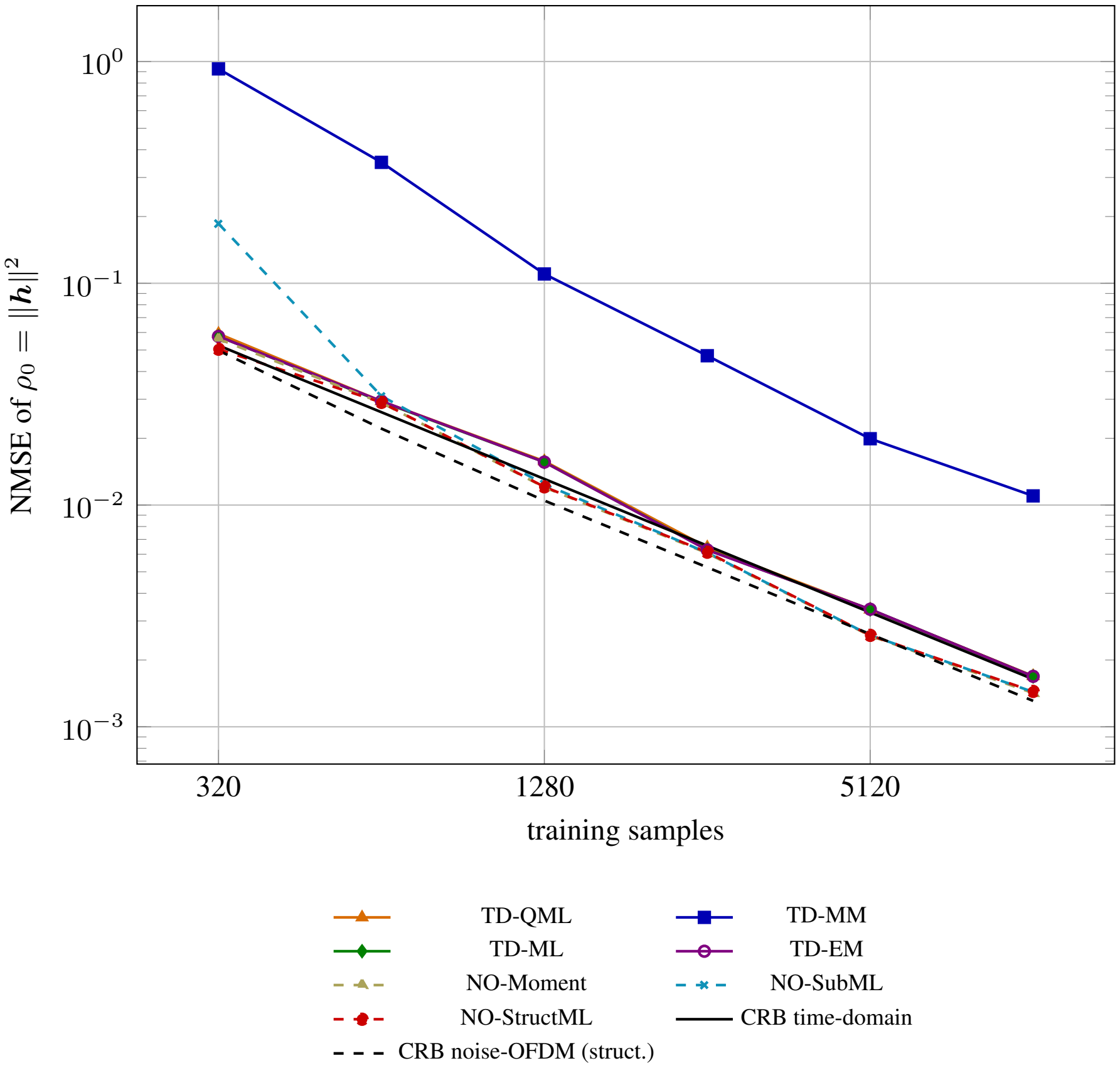
\begin{figure}[t]
\centering
\begin{tikzpicture}
\begin{axis}[xmode=log,ymode=log,width=0.72\columnwidth,height=0.58\columnwidth,
 xlabel={training samples},ylabel={NMSE of $\rho_0=\|\vect{h}\|^2$},grid=major,
 xtick={320,1280,5120},xticklabels={320,1280,5120},
 tick label style={font=\footnotesize},label style={font=\footnotesize},
 legend columns=2,legend style={font=\scriptsize,at={(0.5,-0.17)},anchor=north,draw=none,/tikz/every even column/.append style={column sep=4pt}}]
\addplot[color=orange!85!black,mark=triangle*,solid,mark size=1.6pt,thick] coordinates {(320,5.9209e-02)(640,2.9388e-02)(1280,1.5768e-02)(2560,6.4453e-03)(5120,3.3785e-03)(10240,1.6940e-03)};
\addlegendentry{TD-QML}
\addplot[color=blue!70!black,mark=square*,solid,mark size=1.6pt,thick] coordinates {(320,9.2641e-01)(640,3.5103e-01)(1280,1.1014e-01)(2560,4.7124e-02)(5120,1.9914e-02)(10240,1.0995e-02)};
\addlegendentry{TD-MM}
\addplot[color=green!50!black,mark=diamond*,solid,mark size=1.6pt,thick] coordinates {(320,5.7619e-02)(640,2.9266e-02)(1280,1.5624e-02)(2560,6.2880e-03)(5120,3.3835e-03)(10240,1.6879e-03)};
\addlegendentry{TD-ML}
\addplot[color=violet,mark=o,solid,mark size=1.6pt,thick] coordinates {(320,5.7607e-02)(640,2.9420e-02)(1280,1.5615e-02)(2560,6.2693e-03)(5120,3.3885e-03)(10240,1.6886e-03)};
\addlegendentry{TD-EM}
\addplot[color=yellow!60!black,mark=triangle*,dashed,mark size=1.6pt,thick] coordinates {(320,5.6098e-02)(640,2.8934e-02)(1280,1.2028e-02)(2560,6.0659e-03)(5120,2.5724e-03)(10240,1.4193e-03)};
\addlegendentry{NO-Moment}
\addplot[color=cyan!70!black,mark=x,dashed,mark size=1.6pt,thick] coordinates {(320,1.8579e-01)(640,3.1010e-02)(1280,1.2411e-02)(2560,6.0942e-03)(5120,2.5867e-03)(10240,1.4366e-03)};
\addlegendentry{NO-SubML}
\addplot[color=red!80!black,mark=*,dashed,mark size=1.6pt,thick] coordinates {(320,5.0449e-02)(640,2.9040e-02)(1280,1.2080e-02)(2560,6.1276e-03)(5120,2.5848e-03)(10240,1.4440e-03)};
\addlegendentry{NO-StructML}
\addplot[black,solid,no marks,thick] coordinates {(320,5.2449e-02)(640,2.6224e-02)(1280,1.3112e-02)(2560,6.5561e-03)(5120,3.2781e-03)(10240,1.6390e-03)};
\addlegendentry{CRB time-domain}
\addplot[black,dashed,no marks,thick] coordinates {(320,4.9745e-02)(640,2.2109e-02)(1280,1.0473e-02)(2560,5.2363e-03)(5120,2.6181e-03)(10240,1.3091e-03)};
\addlegendentry{CRB noise-OFDM (struct.)}
\end{axis}
\end{tikzpicture}
\caption{Experiment 1: NMSE of the total gain $\rho_0=\|\vect{h}\|^2$ for all seven estimators.}
\label{fig:sim_R0}
\end{figure}

Figure~\ref{fig:sim_R0} shows the total gain. The sum of the tap powers is the quantity used by the slow-regime energy detector of~\cite{zayyani2026qml}. All estimators except TD-MM reach nearly the same NMSE, and the noise-OFDM estimators are somewhat lower than the time-domain ones at most budgets (for example $1.4\times10^{-3}$ against $1.7\times10^{-3}$ at $B=10240$); TD-MM is about $6.5$ times worse. The noise-OFDM curves lie within about $10\%$ of the CRB at large budgets.

\begin{figure}[t]
\centering
\begin{tikzpicture}
\begin{axis}[xmode=log,ymode=log,width=0.72\columnwidth,height=0.58\columnwidth,
 xlabel={training samples},ylabel={NMSE of $r_i=h_i^2$},grid=major,
 xtick={320,1280,5120},xticklabels={320,1280,5120},
 tick label style={font=\footnotesize},label style={font=\footnotesize},
 legend columns=2,legend style={font=\scriptsize,at={(0.5,-0.17)},anchor=north,draw=none,/tikz/every even column/.append style={column sep=4pt}}]
\addplot[color=orange!85!black,mark=triangle*,solid,mark size=1.6pt,thick] coordinates {(320,9.0872e-01)(640,6.1906e-01)(1280,3.9479e-01)(2560,1.9336e-01)(5120,1.0121e-01)(10240,6.7179e-02)};
\addlegendentry{TD-QML}
\addplot[color=blue!70!black,mark=square*,solid,mark size=1.6pt,thick] coordinates {(320,2.5603e+00)(640,1.2210e+00)(1280,5.8410e-01)(2560,2.2819e-01)(5120,9.4381e-02)(10240,6.3975e-02)};
\addlegendentry{TD-MM}
\addplot[color=green!50!black,mark=diamond*,solid,mark size=1.6pt,thick] coordinates {(320,5.4920e-01)(640,3.4837e-01)(1280,1.6051e-01)(2560,4.8145e-02)(5120,1.7608e-02)(10240,8.6281e-03)};
\addlegendentry{TD-ML}
\addplot[color=violet,mark=o,solid,mark size=1.6pt,thick] coordinates {(320,6.1791e-01)(640,3.8029e-01)(1280,2.2775e-01)(2560,5.2728e-02)(5120,1.7179e-02)(10240,8.8709e-03)};
\addlegendentry{TD-EM}
\addplot[black,solid,no marks,thick] coordinates {(320,2.4533e-01)(640,1.2267e-01)(1280,6.1333e-02)(2560,3.0667e-02)(5120,1.5333e-02)(10240,7.6667e-03)};
\addlegendentry{CRB time-domain}
\end{axis}
\end{tikzpicture}
\caption{Experiment 1: NMSE of the tap powers $r_i=h_i^2$ for the time-domain estimators.}
\label{fig:sim_r}
\end{figure}
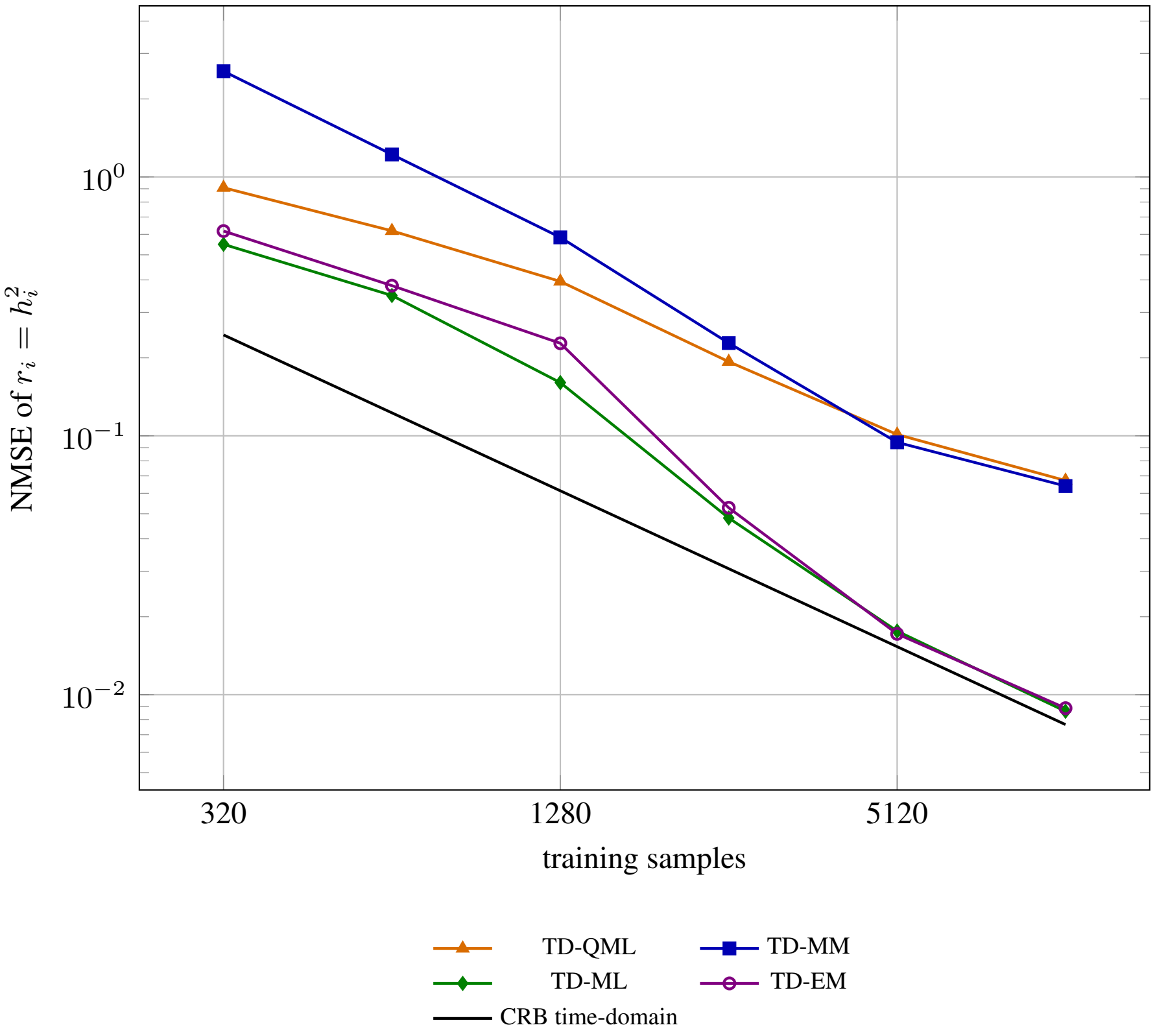

Figure~\ref{fig:sim_r} shows the tap powers. Exact ML and EM clearly outperform the quasi-ML estimator of~\cite{zayyani2026qml}, by a factor of about $8$ at $B=10240$ ($8.6\times10^{-3}$ and $8.9\times10^{-3}$ against $6.7\times10^{-2}$), because the quasi-likelihood ignores the correlation between neighboring samples. In this setting TD-QML is not better than the moment estimator TD-MM at large budgets. EM is less accurate than ML at intermediate budgets (for example $0.23$ against $0.16$ at $B=1280$); we attribute this to its slower convergence under the 100-iteration cap but did not verify it separately.

\textbf{Remarks.} The time-domain estimators recover $\vect{h}$ up to sign, whereas noise-OFDM recovers only the power response, which is all the noncoherent detector needs. In this experiment the structured noise-OFDM estimator reaches an accuracy on $\vect{G}$ comparable to exact time-domain ML, with a closed-form initialization and an $O(KL^2)$ iteration for two-level training (Section~\ref{sec:comp}); the CP overhead is included in the sample budget.

\begin{table}[t]
\centering
\caption{Experiment 1: NMSE at selected training budgets}
\label{tab:sim}
\scriptsize
\setlength{\tabcolsep}{3pt}
\begin{tabular}{@{}lcccc@{}}
\toprule
 & \multicolumn{2}{c}{$G_k$} & $\rho_0$ & $r_i$ \\
\cmidrule(lr){2-3}
Method & 1280 & 10240 & 10240 & 10240 \\
\midrule
TD-QML & -- & -- & 1.69e-03 & 6.72e-02 \\
TD-MM & 1.81e-01 & 2.50e-02 & 1.10e-02 & 6.40e-02 \\
TD-ML & 3.10e-02 & 4.06e-03 & 1.69e-03 & 8.63e-03 \\
TD-EM & 3.33e-02 & 4.06e-03 & 1.69e-03 & 8.87e-03 \\
NO-Moment & 2.46e-01 & 3.06e-02 & 1.42e-03 & -- \\
NO-SubML & 2.51e-01 & 3.06e-02 & 1.44e-03 & -- \\
NO-StructML & 2.82e-02 & 3.36e-03 & 1.44e-03 & -- \\
CRB (time domain) & 3.01e-02 & 3.76e-03 & 1.64e-03 & 7.67e-03 \\
CRB (noise-OFDM, struct.) & 2.58e-02 & 3.23e-03 & 1.31e-03 & -- \\
\bottomrule
\end{tabular}
\end{table}

\subsection{Experiment 2: Detector Comparison}
\label{sec:sim2}
In this experiment, the channel and the transmit variances are those of Experiment 1 ($L=4$, $\vect{h}=[1,-0.6,0.4,0.25]^T$, $\sigma_L^2=0.01$, $\sigma_H^2=1$). For an equal rate, all detectors use $T=N_{\rm c}+N_{\rm cp}=35$ samples per bit, with $N_{\rm c}=32$ and $N_{\rm cp}=3$, so the ISI memory is $m=1$. The SNR is $\rho_0(\sigma_L^2+\sigma_H^2)/(2\sigma_w^2)$, the average received signal power over the variance of the channel noise, and $\sigma_w^2$ is swept so that the SNR runs from $-8$ to $6$~dB. The detectors are the energy detector of~\cite{zayyani2026qml} (first $L-1$ samples of each bit discarded, midpoint threshold), the Whittle detector, DF-Kalman, PSP-MLSE (Section~\ref{sec:td}), and the noise-OFDM detector of Section~\ref{sec:ofdmdet}. The time-domain detectors and the first noise-OFDM detector know the channel; ``NO-OFDM (est.)'' replaces $\vect{G}$ by the structured ML estimate from $S=76$ training symbols (20 independent trainings per SNR point). The Kalman-based detectors use $20{,}000$ bits per SNR point and the other detectors $200{,}000$, so BER values below about $10^{-4}$ rest on very few errors (DF-Kalman and PSP-MLSE show $4$ errors at $4$~dB and $1$ error at $6$~dB). The reference curves are the exact BEP of Proposition~\ref{prop:bep} (reliable above about $10^{-4}$) and the Bhattacharyya bound, both for known $\vect{G}$. 

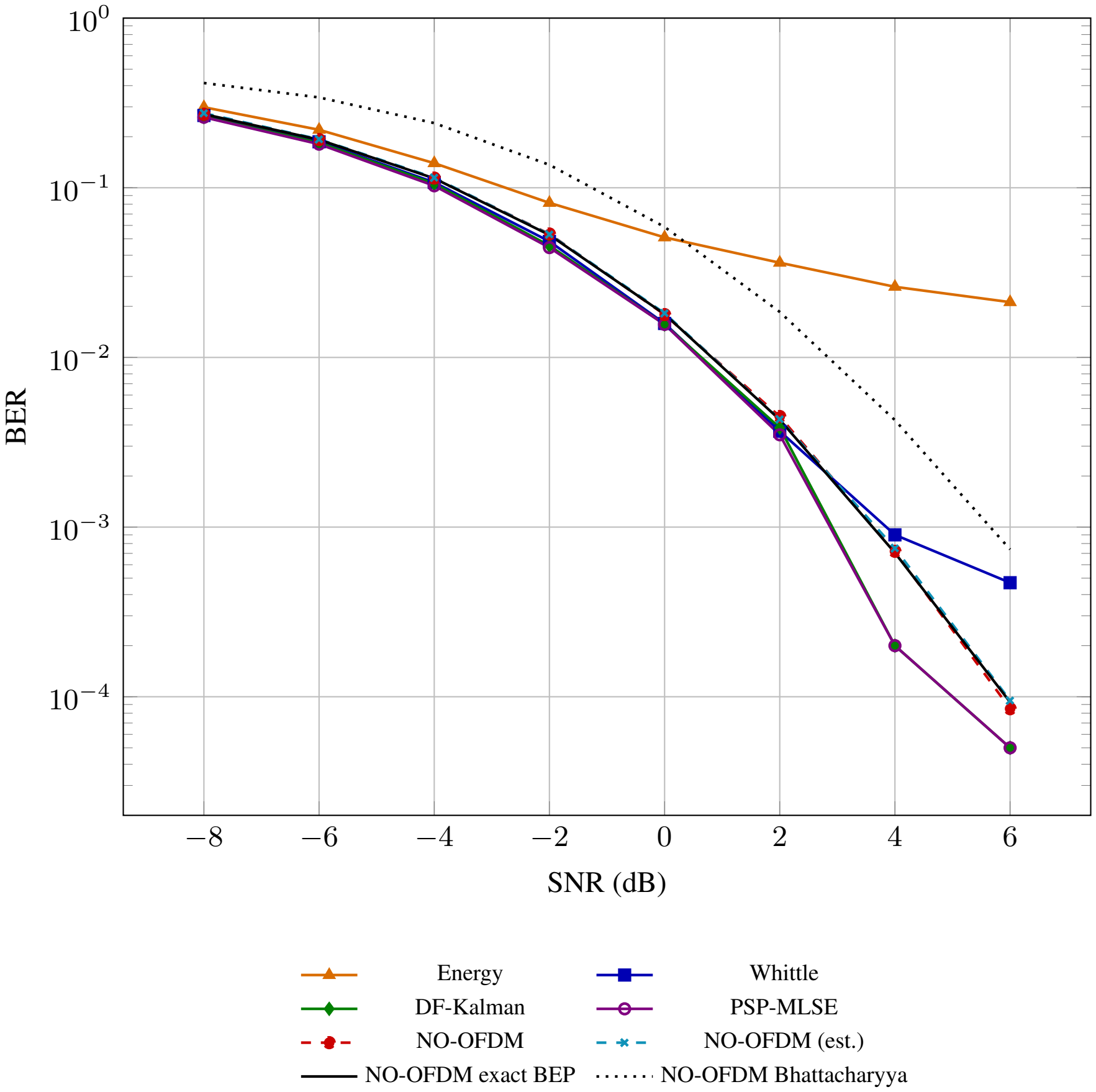
\begin{figure}[t]
\centering
\begin{tikzpicture}
\begin{axis}[ymode=log,width=0.72\columnwidth,height=0.61\columnwidth,
 xlabel={SNR (dB)},ylabel={BER},grid=major,ymin=2e-5,ymax=1,
 xtick={-8,-6,-4,-2,0,2,4,6},
 tick label style={font=\footnotesize},label style={font=\footnotesize},
 legend columns=2,legend style={font=\scriptsize,at={(0.5,-0.17)},anchor=north,draw=none,/tikz/every even column/.append style={column sep=4pt}}]
\addplot[color=orange!85!black,mark=triangle*,solid,mark size=1.6pt,thick] coordinates {(-8,2.9841e-01)(-6,2.1962e-01)(-4,1.3962e-01)(-2,8.1460e-02)(0,5.0990e-02)(2,3.6150e-02)(4,2.6075e-02)(6,2.1175e-02)};
\addlegendentry{Energy}
\addplot[color=blue!70!black,mark=square*,solid,mark size=1.6pt,thick] coordinates {(-8,2.6671e-01)(-6,1.8664e-01)(-4,1.0759e-01)(-2,4.8290e-02)(0,1.5855e-02)(2,3.6750e-03)(4,9.0000e-04)(6,4.7000e-04)};
\addlegendentry{Whittle}
\addplot[color=green!50!black,mark=diamond*,solid,mark size=1.6pt,thick] coordinates {(-8,2.6140e-01)(-6,1.8415e-01)(-4,1.0565e-01)(-2,4.5600e-02)(0,1.5650e-02)(2,3.8500e-03)(4,2.0000e-04)(6,5.0000e-05)};
\addlegendentry{DF-Kalman}
\addplot[color=violet,mark=o,solid,mark size=1.6pt,thick] coordinates {(-8,2.6035e-01)(-6,1.8070e-01)(-4,1.0270e-01)(-2,4.4400e-02)(0,1.5650e-02)(2,3.5000e-03)(4,2.0000e-04)(6,5.0000e-05)};
\addlegendentry{PSP-MLSE}
\addplot[color=red!80!black,mark=*,dashed,mark size=1.6pt,thick] coordinates {(-8,2.7131e-01)(-6,1.9233e-01)(-4,1.1404e-01)(-2,5.3390e-02)(0,1.7885e-02)(2,4.4850e-03)(4,7.2000e-04)(6,8.5000e-05)};
\addlegendentry{NO-OFDM}
\addplot[color=cyan!70!black,mark=x,dashed,mark size=1.6pt,thick] coordinates {(-8,2.7524e-01)(-6,1.9306e-01)(-4,1.1464e-01)(-2,5.3095e-02)(0,1.8220e-02)(2,4.3200e-03)(4,7.5000e-04)(6,9.5000e-05)};
\addlegendentry{NO-OFDM (est.)}
\addplot[black,solid,no marks,thick] coordinates {(-8,2.7168e-01)(-6,1.9200e-01)(-4,1.1356e-01)(-2,5.2703e-02)(0,1.7994e-02)(2,4.2951e-03)(4,7.0512e-04)(6,9.2956e-05)};
\addlegendentry{NO-OFDM exact BEP}
\addplot[black,dotted,no marks,thick] coordinates {(-8,4.1437e-01)(-6,3.4077e-01)(-4,2.4056e-01)(-2,1.3651e-01)(0,5.8773e-02)(2,1.8538e-02)(4,4.2695e-03)(6,7.3917e-04)};
\addlegendentry{NO-OFDM Bhattacharyya}
\end{axis}
\end{tikzpicture}
\caption{Experiment 2: BER versus SNR of the channel noise for the detectors, all at $T=N_{\rm c}+N_{\rm cp}=35$ samples per bit. Time-domain detectors know $\vect{h}$; ``NO-OFDM'' knows $\vect{G}$ and ``NO-OFDM (est.)'' uses $S=76$ training symbols.}
\label{fig:sim_ber}
\end{figure}

Figure~\ref{fig:sim_ber}, and Table~\ref{tab:sim2} show the results. The simulated BER of the noise-OFDM detector agrees with the exact BEP (for example $7.2\times10^{-4}$ against $7.05\times10^{-4}$ at $4$~dB), and the Bhattacharyya bound lies above it by a factor between $1.5$ (at $-8$~dB) and about $8$ (at $6$~dB). The energy detector is by far the weakest and shows an error floor of about $2\times10^{-2}$ at $6$~dB, because its equal weights ignore the spectral shape of the channel and the ISI; the other detectors are more than two orders of magnitude better there. DF-Kalman and PSP-MLSE, which use the exact likelihood of all $35$ samples, are the best, and with $m=1$ they are practically identical. The noise-OFDM detector is close to them at low SNR (BER ratio $1.14$ at $0$~dB and $1.28$ at $2$~dB with respect to PSP-MLSE) and about $3.6$ times higher at $4$~dB, a ratio that rests on only $4$ errors of the time-domain detector. A plausible reason is that noise-OFDM discards the $3$ CP samples ($9\%$ of the samples of each bit), which we did not test separately. The Whittle detector is slightly better than noise-OFDM up to $2$~dB (it uses all $35$ samples) but flattens at higher SNR ($9.0\times10^{-4}$ against $7.2\times10^{-4}$ at $4$~dB and $4.7\times10^{-4}$ against $8.5\times10^{-5}$ at $6$~dB), consistent with its approximation of neglecting the ISI at the start of each bit. Finally, estimating $\vect{G}$ from $S=76$ training symbols costs little: the BER of NO-OFDM (est.) is within $12\%$ of the known-$\vect{G}$ BER at every SNR and within $2\%$ up to $0$~dB, consistent with the second-order penalty of Proposition~\ref{prop:plugin}.

\textbf{Remarks.} In this slow regime ($T=35\gg L=4$) the exact time-domain sequence detectors are the benchmark and noise-OFDM comes close to them with a noncoherent FFT-based receiver of cost $O(N_{\rm c}\log N_{\rm c})$ per bit, without trellis or decision feedback (Section~\ref{sec:comp}). The comparison for short blocks ($T<L$), where the time-domain detectors suffer from strong ISI, is not covered here.

\begin{table}[t]
\centering
\caption{Experiment 2: BER at selected SNR}
\label{tab:sim2}
\small
\begin{tabular}{@{}lcccc@{}}
\toprule
Detector & 0 dB & 2 dB & 4 dB & 6 dB \\
\midrule
Energy & 5.1e-02 & 3.6e-02 & 2.6e-02 & 2.1e-02 \\
Whittle & 1.6e-02 & 3.7e-03 & 9.0e-04 & 4.7e-04 \\
DF-Kalman & 1.6e-02 & 3.9e-03 & 2.0e-04 & 5.0e-05 \\
PSP-MLSE & 1.6e-02 & 3.5e-03 & 2.0e-04 & 5.0e-05 \\
NO-OFDM & 1.8e-02 & 4.5e-03 & 7.2e-04 & 8.5e-05 \\
NO-OFDM (est.) & 1.8e-02 & 4.3e-03 & 7.5e-04 & 9.5e-05 \\
NO-OFDM exact BEP & 1.8e-02 & 4.3e-03 & 7.1e-04 & 9.3e-05 \\
\bottomrule
\end{tabular}
\end{table}

\subsection{Experiment 3: Short Blocks}
\label{sec:sim3}
In this experiment, to stress the time-domain detectors, the channel is longer ($L=8$, $\vect{h}=[1,-0.7,0.5,-0.35,0.25,-0.18,0.12,-0.08]^T$, $\|\vect{h}\|^2=1.98$) and the number of samples per bit is varied, $T\in\{2,3,4,6,8,12,16,23,31,39,55\}$, so that the ISI memory $m=\lceil(L-1)/T\rceil$ ranges from $4$ bits ($T=2$) to $1$ bit ($T\ge8$). The energy, Whittle, DF-Kalman and PSP-MLSE detectors are run at every $T$, with $\sigma_L^2=0.01$, $\sigma_H^2=1$ and known $\vect{h}$; the first $\min(L-1,T-1)$ samples of each bit are discarded by the energy detector. Noise-OFDM requires $N_{\rm c}\ge2(L-1)=14$ and $N_{\rm cp}=L-1=7$; we use $N_{\rm c}\in\{16,24,32,48\}$, i.e., $T=N_{\rm c}+7\in\{23,31,39,55\}$, with known $\vect{G}$. The SNR is $0$ and $4$~dB (defined as in Experiment 2). The Kalman-based detectors use $10{,}000$ bits per point and the others $100{,}000$.

\begin{figure}[t]
\centering
\begin{tikzpicture}
\begin{axis}[xmode=log,ymode=log,width=0.72\columnwidth,height=0.61\columnwidth,
 xlabel={samples per bit $T$},ylabel={BER},grid=major,ymin=5e-5,ymax=1,
 xtick={2,4,8,16,32},xticklabels={2,4,8,16,32},
 tick label style={font=\footnotesize},label style={font=\footnotesize},
 legend columns=2,legend style={font=\scriptsize,at={(0.5,-0.17)},anchor=north,draw=none,/tikz/every even column/.append style={column sep=4pt}}]
\addplot[gray,dotted,forget plot] coordinates {(8,5e-5)(8,1)};
\addplot[color=orange!85!black,mark=triangle*,solid,mark size=1.6pt,thick] coordinates {(2,3.5929e-01)(3,3.3577e-01)(4,3.2463e-01)(6,3.1585e-01)(8,3.1113e-01)(12,1.9437e-01)(16,1.4802e-01)(23,1.0322e-01)(31,7.0720e-02)(39,5.1310e-02)(55,2.6360e-02)};
\addlegendentry{Energy}
\addplot[color=blue!70!black,mark=square*,solid,mark size=1.6pt,thick] coordinates {(2,3.4553e-01)(3,2.8966e-01)(4,2.4340e-01)(6,1.7696e-01)(8,1.3823e-01)(12,8.0620e-02)(16,5.2260e-02)(23,2.5030e-02)(31,1.1440e-02)(39,5.7300e-03)(55,1.3700e-03)};
\addlegendentry{Whittle}
\addplot[color=green!50!black,mark=diamond*,solid,mark size=1.6pt,thick] coordinates {(2,3.0060e-01)(3,2.4490e-01)(4,2.0200e-01)(6,1.2930e-01)(8,8.9900e-02)(12,4.8700e-02)(16,2.6700e-02)(23,7.9000e-03)(31,2.5000e-03)(39,5.0000e-04)(55,1.0000e-04)};
\addlegendentry{DF-Kalman}
\addplot[color=violet,mark=o,solid,mark size=1.6pt,thick] coordinates {(2,2.9020e-01)(3,2.3260e-01)(4,1.8550e-01)(6,1.2190e-01)(8,8.6000e-02)(12,4.7500e-02)(16,2.4100e-02)(23,7.1000e-03)(31,2.2000e-03)(39,5.0000e-04)(55,1.0000e-04)};
\addlegendentry{PSP-MLSE}
\addplot[color=red!80!black,mark=*,dashed,mark size=1.8pt,thick] coordinates {(23,2.2190e-02)(31,6.4900e-03)(39,1.9400e-03)(55,2.0000e-04)};
\addlegendentry{NO-OFDM}
\addplot[black,solid,no marks,thick] coordinates {(23,2.1860e-02)(31,6.4059e-03)(39,1.9626e-03)(55,2.0792e-04)};
\addlegendentry{NO-OFDM exact BEP}
\end{axis}
\end{tikzpicture}
\caption{Experiment 3: BER versus samples per bit $T$ at $4$~dB SNR for the long channel ($L=8$). The dotted vertical line marks $T=L$. Noise-OFDM exists only at $T=N_{\rm c}+L-1\ge23$.}
\label{fig:sim_short}
\end{figure}
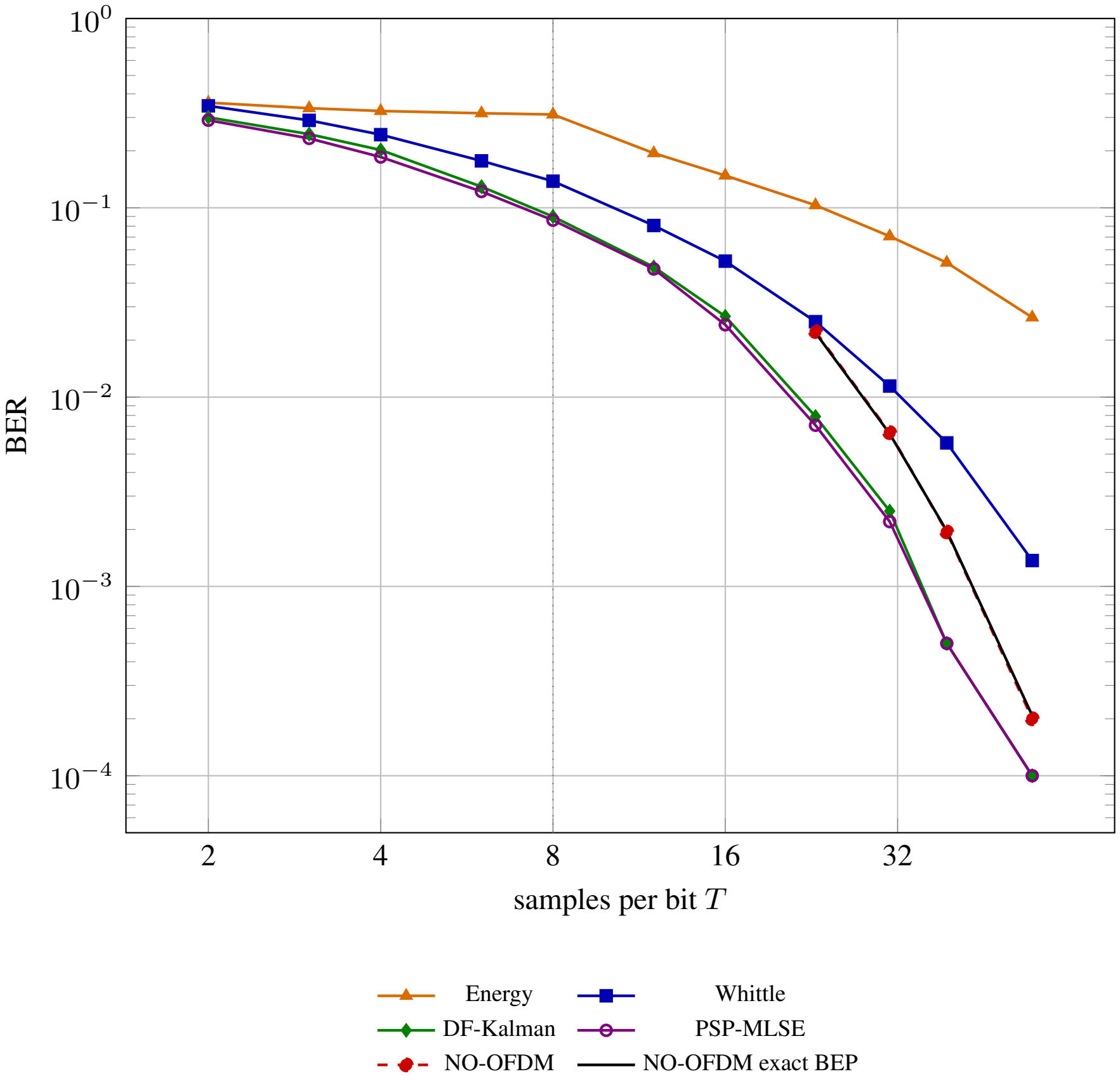

Figure~\ref{fig:sim_short}, and Table~\ref{tab:sim3} show the results. For $T<L$ all time-domain detectors have a high BER at $4$~dB (at $T=2$: $0.29$ for PSP-MLSE, $0.30$ for DF-Kalman, $0.35$ for Whittle and $0.36$ for the energy detector). The exact detectors degrade more gracefully than the simple ones, and for $T\ge8$ DF-Kalman and PSP-MLSE are practically identical ($T=8$: $9.0\times10^{-2}$ and $8.6\times10^{-2}$). The energy detector remains poor at every $T$ (at $T=23$: $0.10$) because it ignores both the ISI and the spectral shape. Noise-OFDM cannot operate below $T=N_{\rm c}+L-1\ge23$ samples per bit, i.e., at a rate of at most $1/23$. At equal $T$ it is clearly better than the energy detector ($2.2\times10^{-2}$ against $0.10$ at $T=23$, and $2.0\times10^{-4}$ against $2.6\times10^{-2}$ at $T=55$) and better than the Whittle detector at $4$~dB ($1.9\times10^{-3}$ against $5.7\times10^{-3}$ at $T=39$, and $2.0\times10^{-4}$ against $1.4\times10^{-3}$ at $T=55$). At $0$~dB the Whittle detector is slightly better than noise-OFDM at $T=55$ ($7.4\times10^{-3}$ against $8.3\times10^{-3}$) because it uses all $55$ samples. However, the exact time-domain sequence detectors are better than noise-OFDM at equal $T$ ($T=23$: $7.1\times10^{-3}$ for PSP-MLSE against $2.2\times10^{-2}$; BER ratios of $3.1$, $3.0$, $3.9$ and $2.0$ at $T=23,31,39,55$, the last two resting on $5$ and $1$ errors of the time-domain detector), and at $T=16$ they already reach $2.4\times10^{-2}$ (PSP-MLSE) and $2.7\times10^{-2}$ (DF-Kalman), which is what noise-OFDM reaches at $T=23$. The same ordering holds at $0$~dB (at $T=23$: $5.5\times10^{-2}$ for PSP-MLSE against $8.6\times10^{-2}$ for noise-OFDM). The simulated noise-OFDM BER again agrees with the exact BEP.

\textbf{Remarks.} In this experiment noise-OFDM does not overtake the exact time-domain detectors in rate or BER: they reach a given BER with about $30\%$ fewer samples per bit, since the CP and the condition $N_{\rm c}\ge2(L-1)$ force at least $3(L-1)$ samples per bit. Its advantage is the receiver: at $T=23$, PSP-MLSE needs $92$ Kalman steps per bit (each of cost $O(L^2)$) and DF-Kalman $46$, whereas noise-OFDM needs one $16$-point FFT and a weighted sum of $9$ terms, and its cost does not grow with the ISI memory (at $T=2$ PSP-MLSE already needs $64$ steps per bit with $16$ survivors). Against the simple time-domain detectors (energy and Whittle), noise-OFDM is much more accurate at equal rate for $T\ge23$, except for the $0$~dB, $T=55$ case above.

\begin{table}[t]
\centering
\caption{Experiment 3: BER at 4~dB for selected $T$ ($L=8$)}
\label{tab:sim3}
\scriptsize
\setlength{\tabcolsep}{3pt}
\begin{tabular}{@{}lccccccc@{}}
\toprule
$T$ & 2 & 4 & 8 & 16 & 23 & 39 & 55 \\
\midrule
Energy & 3.6e-01 & 3.2e-01 & 3.1e-01 & 1.5e-01 & 1.0e-01 & 5.1e-02 & 2.6e-02 \\
Whittle & 3.5e-01 & 2.4e-01 & 1.4e-01 & 5.2e-02 & 2.5e-02 & 5.7e-03 & 1.4e-03 \\
DF-Kalman & 3.0e-01 & 2.0e-01 & 9.0e-02 & 2.7e-02 & 7.9e-03 & 5.0e-04 & 1.0e-04 \\
PSP-MLSE & 2.9e-01 & 1.9e-01 & 8.6e-02 & 2.4e-02 & 7.1e-03 & 5.0e-04 & 1.0e-04 \\
NO-OFDM & -- & -- & -- & -- & 2.2e-02 & 1.9e-03 & 2.0e-04 \\
\bottomrule
\end{tabular}
\end{table}

\section{Conclusion}
\label{sec:concl}
This paper has proposed noise-OFDM for noise-based communication over frequency-selective channels. A cyclic prefix and a DFT turn the memory channel into parallel flat subcarriers whose outputs are independent Gaussian variables with bit-dependent variance, so that the likelihood is exact and separable and the receiver is noncoherent. We showed that the channel power response is identifiable from any training sequence when the number of subcarriers is at least $2(L-1)$, and we developed moment, contrast, per-subcarrier ML, and structured ML estimators. The optimal detector is a spectrally weighted energy detector, for which we derived the exact bit error probability, Chernoff bounds, the high-SNR floor, and the low-SNR gain over equal-weight energy detection, and we showed that the penalty of channel estimation is of second order in the number of training symbols. As a benchmark, we developed the exact-likelihood time-domain receiver, including its identifiability up to a global sign, ML and EM estimators, and sequence detectors.

The simulations support the analysis. At equal training budget, the structured noise-OFDM ML estimator follows its Cram\'er--Rao bound, its error is within about $17\%$ of that of exact time-domain ML over the six budgets tested (ratio between $0.83$ and $1.15$), and at the largest budget it is about $9$ times more accurate than per-subcarrier estimators, while exact time-domain ML and EM are about $8$ times more accurate than the quasi-ML estimator for the tap powers. At equal rate and $T\gg L$, the noise-OFDM detector is close to the exact time-domain sequence detectors at low SNR and much better than the time-domain energy detector, whose error floor exceeds $2\times10^{-2}$; estimating the power response from $76$ training symbols costs at most $12\%$ in BER. For short blocks, however, the exact time-domain sequence detectors reach a given BER with about $30\%$ fewer samples per bit than noise-OFDM, whose CP and the condition $N_{\rm c}\ge2(L-1)$ impose at least $3(L-1)$ samples per bit. Noise-OFDM therefore trades some rate for a receiver whose cost, one FFT and a weighted sum per bit, does not depend on the ISI memory, whereas the cost of the exact sequence detector grows exponentially with it.

The study has limitations. The channel is quasi-static and the time-domain detectors were compared with known channel taps; the experiments use one bit per OFDM symbol, two variance levels, a few fixed channels, and a single implementation environment. Future work includes higher-order variance levels and per-subcarrier bit loading to increase the rate, time-varying channels and multiple antennas, estimation with unknown noise variance (for which the contrast estimator is a starting point), channel estimation for the time-domain detectors in the comparison, and hardware implementation of the noise generator and the FFT-based receiver.

\section*{Acknowledgments}
This work has been partially funded by the xGMobile Project XGM-AFCCT-2026-8-27-1 with resources from EMBRAPII/MCTI (Grant 052/2023 PPI IoT/Manufatura 4.0), by CNPq (302085/2025-4, 306199/2025-4), FAPEMIG (APQ-03162-24, APQ-05305-23, PPE-00124-23, RED-00194-23), and by FINEP (No.~1060/2 contract 01.25.0883.00), by RNP, with resources from MCTIC, Grant No. 01245.020548/2021-07, under the Brazil 6G project of the Radiocommunication Reference Center of Inatel, Brazil. We also acknowledge the support of ABRINT, MODIRUM/GESPI, NIC.br, Volkswagen Truck \& Bus, and Ericsson Brazil. The authors would like to thank Princess Nourah bint Abdulrahman University Researchers Supporting Project number (PNURSP2027R319), Princess Nourah bint Abdulrahman University, Riyadh, Saudi Arabia.

\end{document}